# Charge Compensation and Radial Stability in Relativistic Stars under Nuclear Pressure Constraints

Mohamed I. Nouh[1], Abaker A. Hassaballa[2]**,** Youssef M. Nouh[3]

[1]Astronomy Department, National Research Institute of Astronomy and Geophysics (NRIAG), Helwan 11421, Cairo, Egypt
[2]Center for Scientific Research and Entrepreneurship, Northern Border University, Arar, 73213, Saudi Arabia
[3]Independent researcher, 48 Rostom Street, 11421 Helwan, Cairo, Egypt

Correspondence: abakerh@gmail.com

Abstract. How much electric charge can a change in matter pressure conceal if two stellar radii and the mass at radial instability must agree? We fit neutral and charged Einstein–Maxwell models at $1.418$ and $2.073\,M_\odot$ using four modified Brussels–Montreal pressure laws. We prescribe a proper charge density $\rho_e = \alpha\epsilon$ and use barotropic perturbations with conserved shell charge. For twelve neutral calibrations, the charged pressure reaches the lower edge of a selected nuclear pressure band at $\alpha = 0.290$–$0.423$. At a dimensionless continuation width of $0.12$, eleven contacts admit a common radial limit when the charged high-density slope is $0.30$. The remaining BSk26 model reaches the neutral causal ceiling at $\alpha = 0.393$. Lowering the charged slope to $0.20$ permits all twelve matches. Increasing the width to $0.50$ reduces the counts to five and nine, respectively. At four additional masses, the eleven baseline pairs differ in radius by less than $0.10\,\mathrm{km}$, but at their radial limits the charged stars are $0.21$–$0.47\,\mathrm{km}$ larger. Their moments of inertia at the two reference masses are $3$–$7\%$ smaller under rigid corotation. The required charges are of order $10^{20}\,\mathrm{C}$. These idealized sequences quantify the inverse-problem ambiguity without establishing a mechanism for charge retention.

## 1 Introduction

The masses and radii of neutron stars probe dense matter through a relativistic boundary-value problem. The Tolman –Oppenheimer–Volkoff equations govern the neutral spherical problem [1]. Bekenstein extended the equilibrium problem to a charged fluid matched to a Reissner–Nordström exterior [2]. In that extension, electric charge enters through Maxwell stress, the field contribution to the metric, and the radial Lorentz force. The usual increase of the mass along charged sequences depends on all three effects as well as the relation between the matter pressure and energy density.

A mass–radius comparison can conceal differences in the pressure law. For example, distinct neutral equations of state (EOSs) can give similar tidal deformabilities over a range of masses [3]. In a charged star, the Lorentz force introduces an additional way of changing the pressure gradient. Even if two radii coincide, the two models need not encounter radial instability at the same mass. Conversely, a common limiting mass need not imply agreement elsewhere on the sequence.

At fixed masses, a nonsingular radius Jacobian gives a local two-parameter fit [4, 5]. A third parameter can move the instability mass without changing the fitted radii if it acts only above both central densities. The physical question is how far the fit extends before the pressure leaves an allowed interval or a required sound speed exceeds the speed of light.

We prescribe the proper charge density as a fraction $\alpha$ of the matter energy density in geometric units. The large values explored here probe Einstein–Maxwell equilibrium. Classical charge separation [6] predicts a far smaller scale. We therefore compare the charge required for a structural effect with the electrochemical gradient needed to retain it and with a separate atmospheric equilibrium estimate. The two pulsar masses [7, 8] define reference scales. Each neutral sequence supplies its own target radii.

The main experiment uses four nuclear pressure laws [9]. Each supplies three neutral targets inside the pointwise pressure band of Ref. [10]. At each target we ask whether a charged star can reproduce two radii and a zero-mode mass. Unmodified nuclear fits and smooth composite polytropes [11–15] provide separate controls.

Chandrasekhar and Glazer developed the radial perturbation equations for neutral and charged fluids [16, 17]. Earlier work examined the effect of charge on radial modes [18–20] and the distinction between a mass maximum and a zero of the fundamental frequency [18]. Here the comparison is between different pressure laws constrained to give the same reference observables.

Negreiros et al. [21] studied strange quark stars with charge concentrated near the surface. In the present models, charge follows the bulk matter energy density. Even at equal net charge, a change in its radial distribution changes both the enclosed field and the local Lorentz force. Section 7.1 tests a third prescription in which each baryon carries the same charge throughout a sequence.

The two continuations share a join density, transition width and functional form. Their pressures and derivatives at the join generally differ. We vary the asymptotic derivatives separately and require each matter law to remain causal [22].

We distinguish the first obstruction along a specified sequence from the loss of all matches within a prescribed slope interval. The distinction matters because a pressure contact can be inaccessible at one charged slope and accessible at another. A separate question is whether mobile charge carriers can sustain the required field [12].

The principal contribution is a pressure-constrained test of charge–EOS degeneracy in the Einstein–Maxwell inverse stellar-structure problem. Previous charged-star calculations established the influence of prescribed electric charge on equilibrium and radial oscillations [12–14, 18–20]. Here we jointly match two reference radii at fixed gravitational masses and the first zero of the fundamental radial mode, then determine whether the pressure band and the allowed sound-speed continuation permit the match. The comparison across four nuclear starting laws separates the pressure-contact boundary from the causal boundary. The residual radii, exterior observables and corotating moments of inertia quantify the information that is lost when the three reference quantities are held fixed. The charge-retention calculation establishes the physical scope of these idealized degeneracies.

Sections 2–4 give the stellar equations and numerical checks. Sections 5 and 6 define the reference stars and pressure criterion. Section 7 develops the radial calculation and tests the calibrated families in Sections 7.8–7.11. Sections 8 and 9 discuss the physical limits and conclusions. Appendices A–F give the computational details. The archive contains the extended controls with table and figure labels prefixed R.

## 2 Einstein–Maxwell equilibrium

### 2.1 Matter and electromagnetic conventions

Let $\mathcal{E}$ denote the matter energy density, excluding the electromagnetic field, and let $P$ be the isotropic matter pressure. We use the mass-equivalent density $\rho = \mathcal{E}/c^2$. A physical mass $M_{\mathrm{SI}}$ in kilograms and an electric charge $Q_{\mathrm{SI}}$ in coulombs correspond to lengths $m = GM_{\mathrm{SI}}/c^2$ and $q = GQ_{\mathrm{SI}}/\left(c^2\sqrt{4\pi\epsilon_0 G}\right)$. The matter densities and pressure become $\epsilon = G\mathcal{E}/c^4$ and $\bar{p} = GP/c^4$. The geometrized proper electric charge density $\rho_e$ then has the same units as $\epsilon$. In SI units, the charge-density prescription is $\rho_{Q,\mathrm{SI}} = \alpha\sqrt{4\pi\epsilon_0 G}\,\rho$. The dimensionless coefficient $\alpha$ is a ratio of local proper densities in geometric units.

In areal radius $r$ the temporal potential is $\psi$ and the radial metric coefficient is $f^{-1}$. We write

$$ds^2 = -e^{2\psi(r)}dt^2 + f(r)^{-1}dr^2 + r^2 d\Omega^2, \qquad f(r) = 1 - \frac{2m(r)}{r} + \frac{q(r)^2}{r^2}. \tag{1}$$

The stress–energy consists of a perfect fluid and the radial electric field, with energy density $q^2/(8\pi r^4)$ in the orthonormal frame. The field contributes radial tension and tangential pressure of equal magnitude. Consequently, a fluid that is isotropic in its own rest frame gives an anisotropic total stress–energy. The scalar EOS used below specifies only the matter pressure.

## 2.2 Field equations and mass definitions

Gauss's law uses the proper volume element. Define the interior mass $m_{\mathrm{i}}$ by $f = 1 - 2m_{\mathrm{i}}/r$. Gauss's law and the time component of the Einstein equations give

$$q' = 4\pi r^2 \rho_e f^{-1/2}, \qquad m_{\mathrm{i}}' = 4\pi r^2 \epsilon + \frac{q^2}{2r^2}, \qquad m_{\mathrm{i}} = m - \frac{q^2}{2r}. \tag{2}$$

In particular, differentiating the last relation in Eq. (2) gives

$$m' = 4\pi r^2 \epsilon + \frac{qq'}{r}. \tag{3}$$

The radial Einstein equation and spatial projection of matter conservation yield

$$\psi' = \frac{m + 4\pi r^3 \bar{p} - q^2/r}{r^2 f}, \qquad \bar{p}' = -(\epsilon + \bar{p})\psi' + \frac{qq'}{4\pi r^4}. \tag{4}$$

The $f^{-1/2}$ in Eq. (2) is the conversion from areal radial distance to proper radial distance. The factor occurs once in the Maxwell equation. The $4\pi$ in the Lorentz term of Eq. (4) corresponds to the normalization in which the radial electric field is $q/r^2$. The Maxwell equations and the Euler equations must use the same convention. In particular, inserting a charge measured in coulombs directly into Eqs. (1)–(4) would change the electromagnetic terms by dimension factors. When $\alpha = 0$, regularity gives $q = 0$, and the standard TOV equations follow from Eqs. (3)–(4).

At the center, $m(0) = q(0) = 0$, $f(0) = 1$ and the pressure is finite. The first zero of the matter pressure defines the radius $R$. The density vanishes there for the nuclear and polytropic sequences. The self-bound test in Section 7.1 has finite surface density. Without a surface charge layer, $Q = q(R)$ and $M = m(R)$ give the exterior charge and asymptotic mass. Normalizing time at infinity fixes $\psi(R) = 1/2 \ln f(R)$. The static surface redshift and exterior mass contribution follow from

$$z_R = f(R)^{-1/2} - 1, \qquad M = m_{\mathrm{i}}(R) + \frac{Q^2}{2R}. \tag{5}$$

The last term in Eq. (5) equals the integrated electromagnetic contribution beyond $R$ in the mass convention of Eq. (2). In SI mass units, it is $Q_{\mathrm{SI}}^2/(8\pi\epsilon_0 c^2 R)$. Reporting $m_{\mathrm{i}}(R)$ as the gravitational mass at infinity systematically understates the ADM mass for the Reissner–Nordström exterior. Conversely, adding the exterior term to $m(R)$ would count it twice. We use $C = M/R$ and $\chi = Q/M$ in geometrized units, and report both diagnostics independently. For the computed subextremal configurations, the surface additionally satisfies $R > M + \sqrt{M^2 - Q^2}$. The main-text exterior comparison reports $C$, $\chi$, and the static-emitter redshift for each matched reference star and the limiting configurations.

### 2.3 Constant scales and central expansion

Choose a fixed mass-equivalent density $\rho_\star$ and let $L_\star = c/\sqrt{4\pi G\rho_\star}$. Use the dimensionless variables $x_\star = r/L_\star$, $\mu = m/L_\star$, $v = q/L_\star$, $e = \rho/\rho_\star$, and $p = P/(\rho_\star c^2)$. With $\rho_e = \alpha\epsilon$, Eqs. (2)–(4) become

$$f = 1 - \frac{2\mu}{x_\star} + \frac{v^2}{{x_\star}^2}, \qquad \mathcal{g} = \frac{\mu + {x_\star}^3 p - v^2/x_\star}{{x_\star}^2 f}, \tag{6}$$

$$v_{x_\star} = \frac{\alpha {x_\star}^2 e}{\sqrt{f}}, \qquad \mu_{x_\star} = {x_\star}^2 e + \frac{v v_{x_\star}}{x_\star}, \qquad p_{x_\star} = -(e + p)\mathcal{g} + \frac{v v_{x_\star}}{{x_\star}^4}. \tag{7}$$

With a smooth barotrope and finite $e_c$ and $p_c$, the center has $\mu = e_c {x_\star}^3/3 + O({x_\star}^5)$ and $v = \alpha e_c {x_\star}^3/3 + O({x_\star}^5)$. Inserting the leading terms into Eq. (7) gives

$$p(x_\star) = p_c + \frac{{x_\star}^2}{2}\left[-(e_c + p_c)(e_c/3 + p_c) + \alpha^2 e_c^2/3\right] + O({x_\star}^4). \tag{8}$$

The first electric contribution to the pressure is of order $x_\star^2$ and the first electric term in the mass derivative is of order $x_\star^4$. Equation (8) starts the integration without evaluating inverse powers at the center.

At the surface, the physical radius, mass, electric charge, and local vacuum electric field are obtained from

$$R = L_\star x_{\star,s}, \quad M_{\mathrm{SI}} = \frac{c^2 L_\star \mu_s}{G}, \quad Q_{\mathrm{SI}} = \frac{c^2 L_\star v_s}{G}\sqrt{4\pi\epsilon_0 G}, \quad E_R = \frac{|Q_{\mathrm{SI}}|}{4\pi\epsilon_0 R^2}. \tag{9}$$

The metric, pressure gradient and dimensional conversions use the same fixed $L_\star$. For an Emden length $\ell_{\mathrm{E}}$ the ratio $\ell_{\mathrm{E}}/L_\star$ is fixed at the center. Allowing a radial index to change that ratio would require additional derivative terms.

## 3 Composite barotrope for verification

To define a pressure law shared across central densities, take $\rho_\star = \rho_t$, set $e = \rho/\rho_t$ and $\ell = \ln e$, and prescribe the logarithmic stiffness

$$\Gamma(\ell) = \frac{\Gamma_c + \Gamma_e}{2} + \frac{\Gamma_c - \Gamma_e}{2}\tanh\left(\frac{\ell}{\Delta}\right). \tag{10}$$

Integrating $d\ln p/d\ell = \Gamma$ with $p(1) = k_t$ gives

$$p(e) = k_t \exp\left[\frac{\Gamma_c + \Gamma_e}{2}\,\ell + \frac{(\Gamma_c - \Gamma_e)\Delta}{2}\ln\cosh(\ell/\Delta)\right]. \tag{11}$$

Equation (11) defines a composite polytrope through its logarithmic pressure slope. A substitution of a varying exponent directly into $p = k_t e^{\Gamma(e)}$ would introduce $\ell\, d\Gamma/d\ell$ into the slope. Equation (11) instead fixes the derivative specified in Eq. (10), guarantees pressure continuity, and yields constant-index limits on both sides of the transition. At low density $p \sim K_e e^{\Gamma_e}$ with $K_e = k_t 2^{-(\Gamma_c - \Gamma_e)\Delta/2}$. The high-density branch asymptotes to $K_e e^{\Gamma_c}$, with the same prefactor in the dimensionless density convention of Eq. (11).

Throughout, $c_s^2$ denotes the dimensionless squared matter sound speed, equal to the physical squared speed divided by $c^2$. For the composite barotrope,

$$c_s^2 = \frac{dP}{dE} = \Gamma(l)\frac{p}{e}. \tag{12}$$

Since $\Gamma_c, \Gamma_e > 1$, $p/e$ increases monotonically with $e$. For the adopted ordering $\Gamma_c > \Gamma_e$, $\Gamma$ also increases, so a causal central density and monotonic decrease of $e(r)$ imply causality everywhere. The phenomenological barotrope can be extended to rest-mass density for an isentropic material via $d\mathcal{E} = (\mathcal{E} + P)\, dn_b/n_b$, where $n_b$ is the baryon number density. The isentropic first law determines the density dependence of $n_b$ up to its low-density normalization. The charge ansatz uses $\mathcal{E}$ and does not assume that equilibrium charge per baryon is constant.

The verification model uses $\rho_t = 3 \times 10^{17}\ \mathrm{kg\,m^{-3}}$, $k_t = 0.022$, $\Gamma_e = 1.65$, $\Gamma_c = 2.50$ and $\Delta = 0.28$ (archived Figure R3). Ancillary_controls.docx treats the distinct normalization issue for radial-index laws [15, 23].

## 4 Numerical verification and charged benchmarks

### 4.1 Integration strategy

For the barotropic sequence, the variable $w = e^{\Gamma_e - 1}$ remains regular at the free surface. Setting $a_e = \Gamma_e - 1$ and eliminating $p_{x_\star}$ using Eq. (12) gives

$$w_{x_\star} = \frac{a_e w e}{\Gamma p}\left[-\left(1 + \frac{p}{e}\right)\mathcal{g} + \frac{\alpha v}{{x_\star}^2\sqrt{f}}\right]. \tag{13}$$

The limit $we/p \to 1/K_e$ gives a regular surface event. We integrate with DOP853 [24, 25]. The nuclear calculations start at $x_\star = 10^{-6}$ using Eq. (8). The relative tolerance is $2 \times 10^{-10}$ for scans and $5 \times 10^{-11}$ for the final equilibria. The corresponding absolute tolerances are $8 \times 10^{-13}$ and $2 \times 10^{-13}$, with $2 \times 10^{-15}$ for the surface variable. The step limits are $0.025$ and 0.015. Archived Appendix G gives the distinct composite controls.

A second formulation evolves $u = p^{(\Gamma_e - 1)/\Gamma_e}$, the charge $v$, and the internal mass $m_\mathrm{i}/L_\star$. It evaluates $e$ by scalar inversion of Eq. (11). The mass derivative uses the field-energy form in Eq. (2), and the metric uses $1 - 2(m_\mathrm{i}/L_\star)/x_\star$. In particular, writing $\kappa = (\Gamma_e - 1)/\Gamma_e$, the pressure-variable derivative is $u_{x_\star} = \kappa(u/p)p_{x_\star}$, with $ue/p \to K_e^{-1/\Gamma_e}$ at the boundary. We integrate the pressure, charge, and internal-mass equations using an implicit Radau method, so the variable set, EOS evaluation, mass equation, and time-stepping algorithm differ from those of the primary integration. Both formulations use the same central data and dimensionless conventions.

The mass integral provides a further test. With $m_\mathrm{i}$ expressed in units of $L_\star$, one can compare the full mass directly with

$$\mu_s = \int_0^{x_{\star,s}} {x_\star}^2 e\, dx_\star + \int_0^{x_{\star,s}} \frac{v^2}{2{x_\star}^2}\, dx_\star + \frac{v_s^2}{2x_{\star,s}}. \tag{14}$$

The terms are the matter contribution, interior field contribution, and exterior field contribution in the mass decomposition of Eq. (14). The matter term in the sum has no proper-volume factor. Thus, the integral is distinct from a baryonic mass calculation and cannot be interpreted as a binding-energy estimate. We track Eq. (14) within the primary integration and independently use the internal-mass equation in the Radau calculation.

For nuclear matter, we evaluate Eq. (C4) and Table C2 of Pearson et al. [9]. We use the BSk24 and BSk26 fits directly in Sections 6 and 7.3–7.7. The pressure-constrained experiment in Section 7.8 uses BSk22, BSk24, BSk25 and BSk26 as starting functions. Below $10^8\ \mathrm{kg\,m^{-3}}$, each fit joins continuously in pressure to a $5/3$ power law.

### 4.2 Neutral and weak-field limits

For uniform $n = 1$, $\sigma = 0.15$, and $\rho_c = 1.2 \times 10^{18}\ \mathrm{kg\,m^{-3}}$, the neutral result is $x_s = 2.41983883$ and $\nu_s = 1.39406353$, where $\nu = \mu/[(n+1)\sigma]^{3/2}$. The corresponding physical radius and mass are $12.52476\,\mathrm{km}$ and $1.465897\,M_\odot$. Solving the standard neutral relativistic polytrope in the Emden coordinate gives the same surface and mass to the displayed precision [11]. The neutral uniform-polytrope case tests the scale factors as well as the zero-charge limit.

The Newtonian limit supplies an analytic check with charge retained. For a uniform $n = 1$ law, the leading mass and charge equations give $q = \alpha m$. The electric force reduces the Newtonian effective attraction by the factor $1 - \alpha^2$. Using the dimensionless Emden radius, the equation and regular solution are

$$\frac{1}{x^2}\frac{d}{dx}(x^2\theta_x) = -(1-\alpha^2)\theta, \qquad \theta = \frac{\sin(\sqrt{1-\alpha^2}\,x)}{\sqrt{1-\alpha^2}\,x}. \tag{15}$$

The first zero of the Emden function and the dimensionless enclosed mass there in the weak-field limit follow as

$$x_s = \frac{\pi}{\sqrt{1-\alpha^2}}, \qquad \nu_s = \frac{\pi}{(1-\alpha^2)^{3/2}}. \tag{16}$$

Decreasing $\sigma$ by a factor of 100 reduces the radius and mass errors by about the same factor (archived Table R16). Charge reversal leaves $M$ and $R$ invariant because Eqs. (6)–(7) depend on $v^2$ and $\alpha v$. At $e_c = 4$ the composite control gives $\Delta M/M_0 \simeq 1.0323\alpha^2$ and $\Delta R/R_0 \simeq 0.2923\alpha^2$.

### 4.3 Independent integrations and external checks

Across 24 barotropic pairs and four radial profiles, the two integration methods agree in mass and radius to $3.9 \times 10^{-11}$ relative or better. In the charged polytropes of Ray et al. [12], the internal mass, radius and charge agree within $0.13\%$. The largest reported asymptotic mass exceeds the reconstruction from Eq. (5) by $0.405\,M_\odot$. For the near-extremal case in Ref. [14], the mass differs by $0.33\%$. Archived Appendix G gives the unit conversions, convergence tests and unresolved differences.

## 5 Fiducial mass–radius references

The reference masses are the published medians for PSR J0437−4715 and PSR J0740+6620 [7, 8]. Table 1 gives additional pulsars for the rotation comparison [26, 27] and composite controls. The radii inferred from pulse profiles assume rotating stars and uncharged exteriors. We use model radii for matching, so the residuals quantify structural differences at fixed mass. The public data for PSR J0614−3329 are identified in Ref. [28].

**Table 1. Published pulsar summaries. For the two diagnostic sources, the mass entry gives the median and the symmetric $68\,\%$ half-width $\sigma_M$, and the radius entry gives the median with its lower and upper $68\,\%$ offsets. The stellar radii used in the matched pairs are computed from the neutral nuclear EOSs.**

| Pulsar | Mass ($M_\odot$) | Equatorial radius (km) | Spin (Hz) | Used in this work |
| --- | --- | --- | --- | --- |
| **J0437−4715** | $\mathbf{1.418 \pm 0.037}$ | $\mathbf{11.36^{+0.95}_{-0.63}}$ | **174** | **Reference mass [8]** |
| **J0740+6620** | $\mathbf{2.073 \pm 0.069}$ | $\mathbf{12.49^{+1.28}_{-0.88}}$ | **346** | **Reference mass [7]** |
| **J0614−3329** | **1.44** | **10.29** | **318** | **Rotation context [26]** |
| **J0030+0451** | **1.43** | **12.68** | **205** | **Rotation context [27]** |

# 6 Nuclear pressure calibration and the matching criterion

Figure 1 compares the two unmodified nuclear pressure laws with their charged refits at $\alpha = 0.40$. The standard correction begins at $2 \times 10^{17}\,\mathrm{kg\,m^{-3}}$. The second onset is the mass-equivalent density of the neutral parent at $n_{\mathrm{sat}} = 0.16\,\mathrm{fm^{-3}}$. Both fits use the same target radii. The onset of the core correction and the higher density at which we attach a continuation are distinct.

The cold first law in Section 3 fixes the baryon density up to the limiting energy per baryon $\mu_0$. We integrate $d\ln(n_b/E) = -[P/(E + P)]\,d\ln E$ with $E/n_b \to \mu_0$ at low density. For the BSk crust we adopt the iron limit $\mu_0 = 930.4118\,\mathrm{MeV}$ in Pearson et al. [9, Appendix C]. Between one and two times saturation, the reconstructed neutral mass densities agree with the independent energy fit [9, Eqs. (C1)–(C2)] to within $0.04\%$ on the 41-point grid. We integrate each modified EOS separately. The neutral energy fit cannot determine the baryon density of the refitted fluid.

For BSk24 and BSk26, the saturation onsets are $2.71924$ and $2.71921 \times 10^{17}\,\mathrm{kg\,m^{-3}}$, respectively. We use the beta-equilibrated $\mathrm{N^3LO}$ pointwise band from Fig. 1(a) of Drischler et al. [10], digitized at 41 equally spaced densities over $1 \leq n_b/n_{\mathrm{sat}} \leq 2$. Its lower and upper edges at $1.5n_{\mathrm{sat}}$ are approximately $7.07$ and $10.19\,\mathrm{MeV\,fm^{-3}}$. Standard BSk24 and BSk26 refits give $7.41$ and $5.67\,\mathrm{MeV\,fm^{-3}}$ there. The representative near-saturation interval in Refs. [29, 30] provides additional context.

Neutral BSk24 exceeds the upper edge at 17 points by up to $3.19\,\mathrm{MeV\,fm^{-3}}$. Neutral BSk26 falls below the lower edge at 18 points by up to $0.25\,\mathrm{MeV\,fm^{-3}}$. For the standard charged refits, the counts below the band are 15 and 39, with maximum shortfalls of $0.14$ and $1.45\,\mathrm{MeV\,fm^{-3}}$. The saturation-onset BSk24 refit stays inside throughout. The corresponding BSk26 refit lies below at 40 points by up to $1.19\,\mathrm{MeV\,fm^{-3}}$. If every point of both curves must lie inside this band, neither unmodified neutral parent admits a pair. We therefore report structural feasibility separately from pressure agreement.

Replacing the iron limit by $m_n c^2$ at fixed standard pressure laws changes the two charged counts to 10 and 37. Varying that neutron normalization by $\pm 1\%$ gives ranges of 0–15 and 35–39. The BSk26 pressure deficit persists, whereas the BSk24 count depends strongly on the density calibration. The points are correlated, and the counts are descriptive. They carry no interpretation as joint exclusion probabilities.

We call the fixed onset $2 \times 10^{17}\,\mathrm{kg\,m^{-3}}$ case $B$. For case $S$, the correction starts at the saturation density of the actual neutral barotrope, using the iron normalization. The comparison convention with $\mu_0 = m_n c^2$ is denoted by $\mathrm{S}_n$. Case $B$ can alter matter below the tested interval. Section 7.8 therefore uses $S$ for the primary comparison. The neutral calibration itself still modifies part of the sub-saturation EOS, which the band does not test.

We define the signed pressure clearance $g_P = \min_{i,n_b}\{P_i - P_-, P_+ - P_i\}$ over both stars and the tested densities. A negative value measures the largest excursion outside the band. The pointwise one-standard-deviation edges [10] are correlated across densities. Fitting and testing against the same band measures conditional freedom in the pressure law. Independent information is needed to validate the modified EOSs.

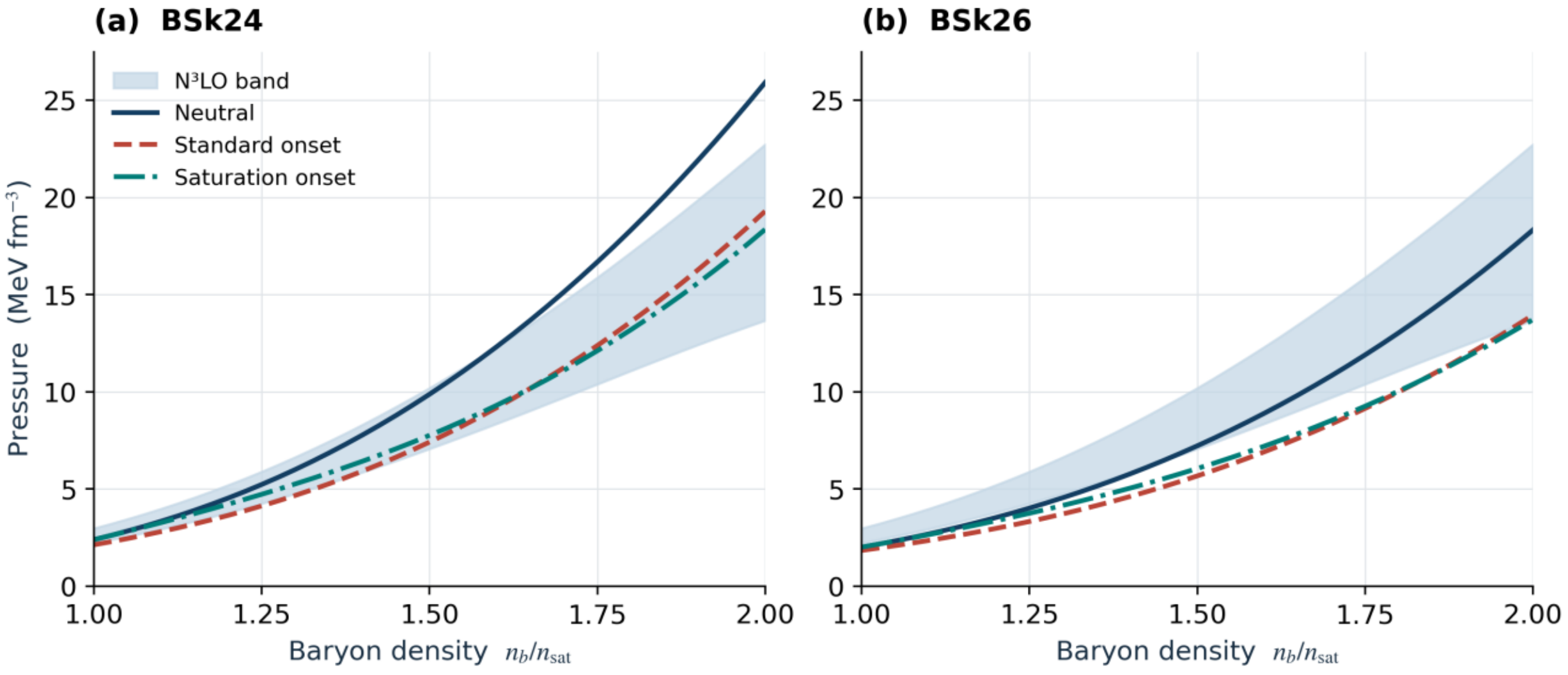

**Figure 1. Matter pressure at fixed baryon density for neutral and charged ($\alpha = 0.40$) BSk24 and BSk26 models. Both refits use Eq. (23). Shading gives the pointwise $\mathrm{N^3LO}$ band of Ref. [10].**

Let $M_{0,N}(s)$ and $M_{0,C}(s)$ be the first detected zero-mode masses. We vary the high-density slope $s = dP/dE$ on $[L, 1]$. The lower bound $L$ specifies how much softening is allowed in the model. Causality sets the upper bound. For continuous increasing curves with the charged mass higher at equal slope, the signed overlap is

$$H(L) = M_{0,N}(1) - M_{0,C}(L). \tag{17}$$

If $H(L) > 0$, the intervals overlap by $H(L)$. At $H(L) = 0$, they meet. For $H(L) < 0$, the gap is $-|H(L)|$. The critical charged slope $s_C^*$ satisfies $M_{0,C}(s_C^*) = M_{0,N}(1)$. We also denote this slope by $s^*$. A change of ordering or a turning point requires inspection of both full mass ranges.

At fixed $s_C$, we solve $M_{0,N}(s_N) = M_{0,C}(s_C)$ for $s_N$ and check the slope bounds. When both slopes are free, we search for any such pair in $[L, 1]^2$. Under the ordering above, a match at $s_C = L$ is sufficient for existence. We report $\Delta s = s_N - L$ there. The slope contrast concerns only the continuation.

# 7 How much softening offsets charge?

## 7.1 Radial oscillations with charge advected by the fluid

The baseline model treats the matter as a single cold fluid in local chemical equilibrium, with an imposed advected net charge. Internal reactions may redistribute species while conserving the shell charge. There is no relative electric current, heat flux or separate composition variable. The pressure perturbation follows the equilibrium barotrope by assumption. Freezing the shell charge alone does not fix the reaction rates or the adiabatic derivative [31].

We linearize the adiabatic, spherically symmetric fluid and Einstein–Maxwell equations with no charge flux relative to the matter. Each fluid shell retains its enclosed charge, so the Lagrangian change $\Delta v$ of the dimensionless charge $v = q/L_\star$ vanishes. The background proper charge density is proportional to energy density. We use the dimensionless radius $x_\star$, metric function $f$, and potential gradient $g$ of Section 2.3. Write $\psi$ for the temporal metric function, $h = e + p$ for the dimensionless enthalpy density, $c_s^2 = dP/dE$ for the sound-speed ratio, and $\xi$ for the radial displacement in units of the length scale $L_\star$. Conservation of baryon number and the adiabatic pressure law give

$$\Delta v = 0, \qquad \zeta = {x_\star}^2 e^{-\psi}\xi, \qquad \Delta p = -h c_s^2 \frac{e^{\psi}}{{x_\star}^2}\zeta'. \tag{18}$$

Primes denote derivatives with respect to the dimensionless areal radius. The shell-charge-conserving pulsation equation has Sturm–Liouville coefficient $\mathcal{P}$ [16–19].

$$(\mathcal{P}\zeta')' + (\mathcal{V} + \Omega^2 \mathcal{W})\zeta = 0. \tag{19}$$

$$\mathcal{P} = \frac{h c_s^2 e^{3\psi}}{{x_\star}^2\sqrt{f}}, \qquad \mathcal{W} = \frac{h e^{\psi}}{{x_\star}^2 f^{3/2}}, \qquad \mathcal{V} = \frac{e^{3\psi}}{{x_\star}^2\sqrt{f}}T. \tag{20}$$

$$T = h\left[\frac{4g}{x_\star} + g^2 - \frac{2p + v^2/{x_\star}^4}{f}\right] - \frac{4vv'}{{x_\star}^5}, \qquad g = \psi'. \tag{21}$$

To obtain Eq. (21), write $x = x_\star$ and $D = \Delta p$. Conservation of the enclosed shell charge implies $\delta v = -\xi v'$. Compression changes both the proper shell volume and the matter energy per baryon. The equilibrium proportionality between charge density and energy density therefore need not persist during a displacement. With $\xi$ denoting an absolute displacement, the first-order pressure equation of [18, Eqs. (11)–(12)] takes the form

$$D' + \left(g + \frac{xh}{f}\right)D = \xi\left\{h\left[\frac{\Omega^2 \exp(-2\psi)}{f} + g^2 - \frac{2p + v^2/x^4}{f}\right] - \frac{4p'}{x}\right\}.$$

Equation (7) gives $-4p'/x = 4hg/x - 4vv'/x^5$. The second term is the explicit charge-gradient contribution to $\mathcal{T}$. Since $f'/(2f) = g - xh/f$, the integrating factor is $\exp(2\psi)/\sqrt{f}$. Multiplying by that factor and substituting Eq. (18) changes the left side into $-(\mathcal{P}\zeta')'$. Moving the right side to the same side gives Eqs. (19)–(21), including the weight of $\Omega^2$.

The physical squared angular frequency at infinity is $(c/L_\star)^2\Omega^2$. The displacement variable obeys $\zeta = O(x_\star^3)$ at the center and $\Delta p = 0$ at the surface. We integrate the potential gradient outward and shift $\psi$ to match the exterior lapse. We interpolate $\zeta/x_\star^3$ with linear elements on a cosine-spaced mesh and use five Gauss–Legendre points per element. The smallest generalized eigenvalue controls radial stability.

The neutral SLy maximum is $2.04806\,M_\odot$, consistent with the published $2.05\,M_\odot$ [32, 33]. The fundamental $\Omega^2$ changes from $+0.0285$ to $-0.0279$ across a $\pm 2\%$ interval in central density and is $-1.68 \times 10^{-6}$ at the maximum. Archived Appendices D and E give composite and nuclear checks.

For the fixed-$\alpha$ test in Sec. 6.2 of Arbañil and Malheiro [18], we use the MIT bag EOS $P = (E - 4B)/3$ with $B = 60\,\mathrm{MeV\,fm^{-3}}$ and proper charge density proportional to $E$. We set $\rho_\star = 4B/c^2$, stop at $P = 0$ with $E = 4B$ on the fluid side and impose $\Delta p = 0$ there. The surface lapse matches the exterior with time normalized at infinity. The finite density at the boundary distinguishes the test from the nuclear sequences.

Figure 12 of Arbañil and Malheiro [18] gives graphical markers for the radial zeros. At $\alpha = 0.70$ the upper marker lies near $768\,\mathrm{MeV\,fm^{-3}}$. The 960-element result is $788.159\,\mathrm{MeV\,fm^{-3}}$, in agreement with a separate shooting calculation in log radius. The $2.6\%$ difference exceeds the graphical half-width. The radius differs by only $7\,\mathrm{m}$. Appendix B.3 compares all three markers. The density discrepancy remains unresolved.

For stiffness matrix $K$ and weight matrix $W$, we solve $Wu = \mu(K + \eta W)u$ and use $\Omega_0^2 = 1/\mu_{\mathrm{max}} - \eta$. We start with $\eta = 0.25$ and increase it if needed for positive definiteness. On a stable test with $\eta = 0$, the difference from shooting falls from $1.22 \times 10^{-6}$ at 120 elements to $1.91 \times 10^{-8}$ at 960. The direct extraction of the smallest eigenvalue loses precision on the finest mesh. We use the shifted calculation for the compensation results.

For $p = e^2$ the cold first law gives $n = e/(1 + e)$. At fixed charge per baryon, the first mass maximum predicts the radial zero. Across five charge coefficients, the central densities agree to within $5.3 \times 10^{-8}$ fractionally. On six analytic charged backgrounds, the critical adiabatic indices agree with the printed values in Table III of Masa et al. [19] to within $1.8 \times 10^{-6}$ fractionally. Appendix B gives both tests.

## 7.2 Sound-speed continuation at a common density

A continuation changes the pressure only above $e_0$, where $e = \rho/\rho_\star$ and $\rho_\star = 3.0 \times 10^{17}\,\mathrm{kg\,m^{-3}}$. Each nuclear EOS comparison uses a common $e_0$, set at $1.002$ times the highest central density of the heavier reference configurations being compared. Denote the parent pressure and sound-speed ratio there by $p_0$ and $c_0^2$. The continued law with width $\delta_e$ is

$$\frac{dp}{de} = s + (c_0^2 - s)e^{-t}, \qquad p = p_0 + \delta_e[st + (c_0^2 - s)(1 - e^{-t})], \qquad t = \frac{e - e_0}{\delta_e}. \tag{22}$$

The interpolation joins pressure and its first derivative continuously. Its derivative stays between $c_0^2$ and $s$, so a causal extension also requires a causal parent through the join. The baseline width is $\delta e = 0.12$. The structural survey uses 15 slopes (Appendix A). The calibrated survey in Section 7.9 uses 17 equally spaced slopes and the same four widths.

## 7.3 Unified nuclear EOS fits and radial limits

The uncontinued neutral BSk24 model reaches its first equilibrium maximum at $2.279\,M_\odot$. The neutral BSk26 model reaches its causal cutoff at $2.150\,M_\odot$. Both sequences provide reference stars at $1.418$ and $2.073\,M_\odot$. To recover their radii at each prescribed charge coefficient, we solve for $A$ and $B$ in the pressure correction below. Here $p_{\mathrm{nuc}}$ is the original dimensionless nuclear pressure, and $\rho_{\mathrm{on}}$ is the mass-equivalent density at which the correction begins.

$$\ln\frac{p(e)}{p_{\mathrm{nuc}}(e)} = \left[1 - e^{-(z/0.5)^2}\right](A + Bz), \qquad z = \max\left(0, \ln\frac{\rho}{\rho_{on}}\right). \tag{23}$$

The standard onset is $\rho_{\mathrm{on}} = 2 \times 10^{17}\,\mathrm{kg\,m^{-3}}$. Both the correction and its first derivative vanish at the onset. At $\alpha = 0.40$ we obtain $(A, B) = (-0.41278046, 0.13101317)$ for BSk24 and $(-0.28639002, 0.02213758)$ for BSk26. Fits at both charge levels recover the two target radii within $10^{-6}\,\mathrm{km}$. The archive gives the coefficients at full numerical precision. Section 7.5 compares the standard and saturation onsets.

At each fixed target mass, we evaluate the radius response to $A$ and $B$ by solving again for the central density after each coefficient perturbation. Archived Table R11 gives the singular values of the resulting two-by-two matrix for the standard fits and for the onset controls normalized to the neutron mass. The nonzero smaller singular values support local invertibility at the recovered solutions. A radius perturbation along the less sensitive direction can require a coefficient change about 14–16 times larger than an equal perturbation along the more sensitive direction. The fit alone cannot establish global uniqueness or physical admissibility.

**Table 2. Zero-mode masses for a common continuation density within each EOS. The onset is $\rho_{on} = 2 \times 10^{17}\,kg\,m^{-3}$ and the width is $\delta_e = 0.12$. The density column uses units of $3.0 \times 10^{17}\,kg\,m^{-3}$, and masses are in solar units.**

| EOS | $\alpha$ | Join $e_0$ | $c_0^2$ | $s = 0.30$ | $s = 0.65$ | $s = 1.00$ |
| --- | --- | --- | --- | --- | --- | --- |
| **BSk24** | **0.00** | **4.15576** | **0.63253** | **2.16247** | **2.25592** | **2.34974** |
| **BSk24** | **0.20** | **4.15576** | **0.61132** | **2.18414** | **2.29129** | **2.39564** |
| **BSk24** | **0.40** | **4.15576** | **0.56398** | **2.26829** | **2.42152** | **2.55721** |
| **BSk26** | **0.00** | **5.81271** | **0.85065** | **2.10985** | **2.14028** | **2.17489** |
| **BSk26** | **0.20** | **5.81271** | **0.79943** | **2.12123** | **2.15861** | **2.20113** |
| **BSk26** | **0.40** | **5.81271** | **0.67694** | **2.16541** | **2.23040** | **2.30112** |

Table 2 gives the zero-mode masses as functions of the asymptotic slope and the prescribed charge. At $\alpha = 0.40$, the two limiting-mass intervals overlap by $0.08144\,M_\odot$ for BSk24 and $0.00948\,M_\odot$ for BSk26. Reducing $\alpha$ to $0.20$ increases the widths to $0.16559$ and $0.05365\,M_\odot$, respectively.

At equal asymptotic slopes, the charged model has the higher limiting mass at every point of the standard ten-slope control grid (archived Table R12). The increase at $\alpha = 0.40$ spans $0.1058$–$0.2075\,M_\odot$ for BSk24 and $0.0556$–$0.1262\,M_\odot$ for BSk26. The wider BSk24 overlap therefore does not mean that charge has a smaller effect. Its neutral mass range responds more strongly to changes in slope.

In each EOS, we choose $s = 0.30$, the lower sampled charged slope, and solve for the neutral slope at the same zero-mode mass. BSk24 matches at $2.26829\,M_\odot$ with neutral $s = 0.694204$. BSk26 matches at $2.16541\,M_\odot$ with neutral $s = 0.906628$. Both examples are at the lower edge of their respective intersections. The largest sampled $dP/dE$ through the matched BSk24 zero modes is $0.69420$ (neutral) and $0.56398$ (charged). Tables 3 and 4 report the exterior observables, and archived Appendix E gives the numerical audit. Figure 2(a) illustrates the degeneracy for BSk24 by displaying the two coincident reference configurations and the distinct radii at the common zero-mode mass. Figure 2(b) shows that the difference between charged and neutral limiting masses varies with the chosen continuation slope. The intersections of the accessible mass intervals allow the simultaneous match.

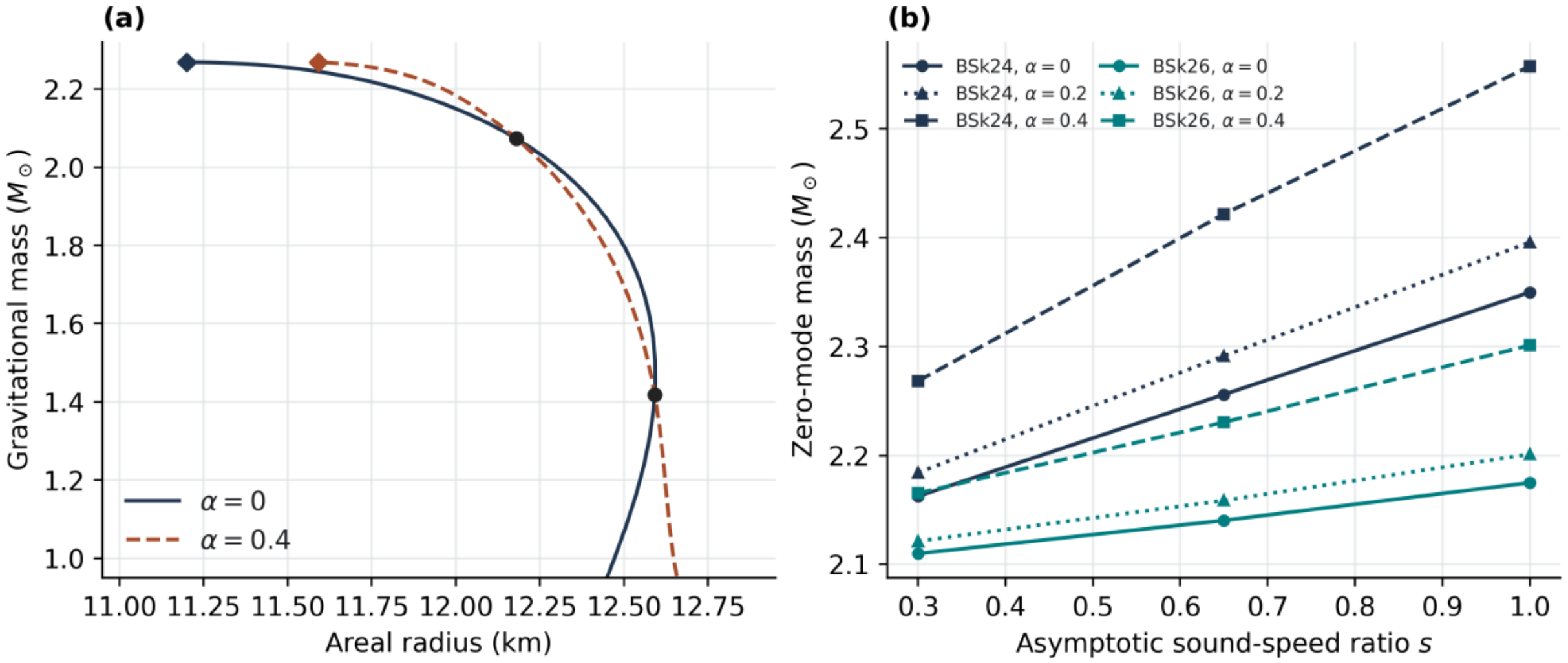

**Figure 2. (a) The BSk24 matched pair. Circles mark the two common reference configurations, and diamonds mark the radial zero modes. (b) BSk24 and BSk26 zero-mode masses at the three slopes for $\alpha = 0$, $0.20$, and 0.40. All three charge cases for each EOS use the same join density. Lines connect sampled models.**

**Table 3. Exterior diagnostics at the two reference masses. The final column gives the percentage change from the neutral static-emitter redshift at the same mass and radius.**

| EOS | $M/M_\odot$ | $\alpha$ | $R$ (km) | $C$ | $\chi = Q/M$ | $z_R$ | $\Delta z_R/z_{R,0}$ |
|---|---|---|---|---|---|---|---|
| BSk24 | 1.418 | 0.00 | 12.5914 | 0.166293 | 0.000000 | 0.224058 | +0.00 % |
| BSk24 | 1.418 | 0.20 | 12.5914 | 0.166293 | 0.228479 | 0.222737 | −0.59 % |
| BSk24 | 1.418 | 0.40 | 12.5914 | 0.166293 | 0.448894 | 0.218980 | −2.27 % |
| BSk24 | 2.073 | 0.00 | 12.1800 | 0.251318 | 0.000000 | 0.417955 | +0.00 % |
| BSk24 | 2.073 | 0.20 | 12.1800 | 0.251318 | 0.248740 | 0.412417 | −1.32 % |
| BSk24 | 2.073 | 0.40 | 12.1800 | 0.251318 | 0.480075 | 0.397650 | −4.86 % |
| BSk26 | 1.418 | 0.00 | 11.7712 | 0.177879 | 0.000000 | 0.245878 | +0.00 % |
| BSk26 | 1.418 | 0.20 | 11.7712 | 0.177879 | 0.231233 | 0.244245 | −0.66 % |
| BSk26 | 1.418 | 0.40 | 11.7712 | 0.177879 | 0.453367 | 0.239637 | −2.54 % |
| BSk26 | 2.073 | 0.00 | 11.0063 | 0.278117 | 0.000000 | 0.501145 | +0.00 % |
| BSk26 | 2.073 | 0.20 | 11.0063 | 0.278117 | 0.257395 | 0.492552 | −1.71 % |
| BSk26 | 2.073 | 0.40 | 11.0063 | 0.278117 | 0.492960 | 0.470329 | −6.15 % |

**Table 4. Exterior observables at the matched zero modes. For each EOS, the two charge cases use the common join in Table 2. The percentage difference is relative to the neutral endpoint.**

| EOS | $\alpha$ | $s$ | $M/M_\odot$ | $R$ (km) | $\chi = Q/M$ | $z_R$ | $\Delta z_R/z_{R,0}$ |
|---|---|---|---|---|---|---|---|
| BSk24 | 0.00 | 0.694204 | 2.26829 | 11.20018 | 0.000000 | 0.577399 | +0.00 % |
| BSk24 | 0.40 | 0.300000 | 2.26829 | 11.59210 | 0.498383 | 0.502686 | −12.94 % |
| BSk26 | 0.00 | 0.906628 | 2.16541 | 10.27390 | 0.000000 | 0.627468 | +0.00 % |
| BSk26 | 0.40 | 0.300000 | 2.16541 | 10.60104 | 0.505319 | 0.543054 | −13.45 % |

At fixed $M$ and $R$, the charged exterior lapse lowers the static-emitter redshift. For $\alpha = 0.20$, the BSk24 anchor reductions are 0.59 % and 1.32 %, compared with 2.27 % and 4.86 % at $\alpha = 0.40$. For BSk26, the corresponding reductions are 0.66 % and 1.71 % at $\alpha = 0.20$ and 2.54 % and 6.15 % at $\alpha = 0.40$. At the respective matched zero modes, the charged radii are larger by 0.392 and 0.327 km, and the redshifts are lower by $12.94\,\%$ and $13.45\,\%$ for BSk24 and BSk26. The endpoint redshifts depend on the changed compactness and the charge term.

At each charged endpoint in Table 4, we first set $Q = 0$ in Eq. (5) at fixed mass and charged radius. The radius change alone contributes $-6.62$ and $-6.36$ percentage points. Restoring the charge adds $-6.32$ and $-7.10$ points. The decomposition depends on the order of the changes.

## 7.4 Separating charge, core refitting, and join density

At fixed $s = 0.65$, changing only the charge in the BSk24 pressure law increases the zero-mode mass by $0.33097$ solar masses. Refitting the charged core at the same join lowers it by $0.16537$ solar masses. Moving the refitted charged model to a join $0.2\,\%$ above its own heavier reference center increases the mass by a further $0.00656$ solar masses. The fixed-EOS charged case in Table 5 is a charge-only control. The two refitted charged cases preserve both BSk24 reference radii.

**Table 5. BSk24 zero-mode masses for the stepwise control at fixed $s = 0.65$. The four rows isolate the effects of charge, a core refit, and a change of continuation density.**

| Pressure law | $\alpha$ | Join $e_0$ | $c_0^2$ | Zero-mode $M/M_\odot$ |
| --- | --- | --- | --- | --- |
| Neutral BSk24 | **0.00** | **4.15576** | **0.63253** | **2.25592** |
| Same EOS and join | **0.40** | **4.15576** | **0.63253** | **2.58689** |
| Charged refit, same join | **0.40** | **4.15576** | **0.56398** | **2.42152** |
| Charged refit, earlier join | **0.40** | **3.94551** | **0.53609** | **2.42808** |

Along the fixed-$\alpha$ sequences, the prescribed charge density is reset at each central density, so the charge assigned to individual fluid shells can change along the sequence. The radial perturbation conserves the enclosed charge of each shell. The tangent to the equilibrium sequence need not satisfy that constraint, so the mass maximum and radial zero mode need not coincide [18, 19]. In archived Table R8, the difference between the equilibrium mass maximum and the zero-mode mass is about $3 \times 10^{-3}\,M_\odot$ for the uncontinued charged fits, $2.3 \times 10^{-3}\,M_\odot$ for the continued BSk24 fit at $s = 1$, and about $10^{-3}\,M_\odot$ at $s = 0.30$. In contrast, it vanishes within resolution for neutral sequences.

## 7.5 Structural overlap without a pressure requirement

We replace the factor $1 - \exp(-4z^2)$ in Eq. (23) by $4z^2/(1 + 4z^2)$ as a second pressure prescription; the two factors have the same leading term at the onset, but the rational factor approaches unity more slowly. Each fit uses its own $A, B$ at the same masses. The main grid combines two EOSs, two nonzero charge levels and two onsets with four widths for the exponential form and the reference width for the rational form, giving 40 comparisons. The uncharged model is shared wherever the EOS, join, and width coincide.

The structural control grid has increased zero-mode masses and a positive charged excess at all 15 slopes. A direct mode solve verifies the interpolated critical slopes for the 38 bracketed cases. Appendix A gives the resolutions, and archived Tables R14 and R15 give the endpoints.

For $L = 0.30$, 33 of 40 parameter combinations admit a common zero-mode mass. For $L = 0.20$, the count increases to 38. The two remaining gaps occur for the BSk26 saturation-onset exponential fit at $\alpha = 0.40$ and widths $0.30$ and $0.50$. These counts depend on how the grid is populated. They measure neither an EOS probability nor the frequency of charged stars. Under the strict two-curve pressure criterion in Section 6, none of these 40 pairs pass. Table 6 summarizes the reference-width results and shows that changes to the onset and the correction shape can reduce the range of allowed matched slopes.

**Table 6. Structural overlap at $\delta_e = 0.12$ and $L = 0.30$. $B$ is the fixed onset, and $S$ is saturation. Fe denotes the iron normalization. A dash indicates no match. Neither original neutral parent lies wholly inside the band.**

| EOS | $\alpha$ | Onset/norm. | Form | $H/M_\odot$ | $s_*$ | $\Delta s$ |
| --- | --- | --- | --- | --- | --- | --- |
| BSk24 | 0.20 | $B$ / Fe | Exp. | +0.16559 | 0.8393 | 0.0873 |
| BSk24 | 0.20 | $S$ / Fe | Exp. | +0.15758 | 0.8188 | 0.1181 |
| BSk24 | 0.40 | $B$ / Fe | Exp. | +0.08144 | 0.4875 | 0.3942 |
| BSk24 | 0.40 | $B$ / Fe | Rat. | +0.07419 | 0.4729 | 0.4202 |
| BSk24 | 0.40 | $S$ / Fe | Exp. | +0.03667 | 0.3911 | 0.5578 |
| BSk24 | 0.40 | $S$ / Fe | Rat. | +0.02920 | 0.3735 | 0.5860 |
| BSk26 | 0.20 | $B$ / Fe | Exp. | +0.05365 | 0.7868 | 0.1374 |
| BSk26 | 0.20 | $S$ / Fe | Exp. | +0.05135 | 0.7679 | 0.1642 |
| BSk26 | 0.40 | $B$ / Fe | Exp. | +0.00948 | 0.3563 | 0.6066 |
| BSk26 | 0.40 | $B$ / Fe | Rat. | +0.00545 | 0.3327 | 0.6464 |
| BSk26 | 0.40 | $S$ / Fe | Exp. | −0.00450 | 0.2726 | — |
| BSk26 | 0.40 | $S$ / Fe | Rat. | −0.01002 | 0.2385 | — |

At $\alpha = 0.40$, moving the correction onset to saturation raises the BSk24 slope contrast from 0.394 to 0.558. BSk26 develops a gap of $0.00450\,M_\odot$ at $L = 0.30$. Its critical slope is 0.2726 for the exponential correction and 0.2385 for the rational form. Both lie between the two tested floors.

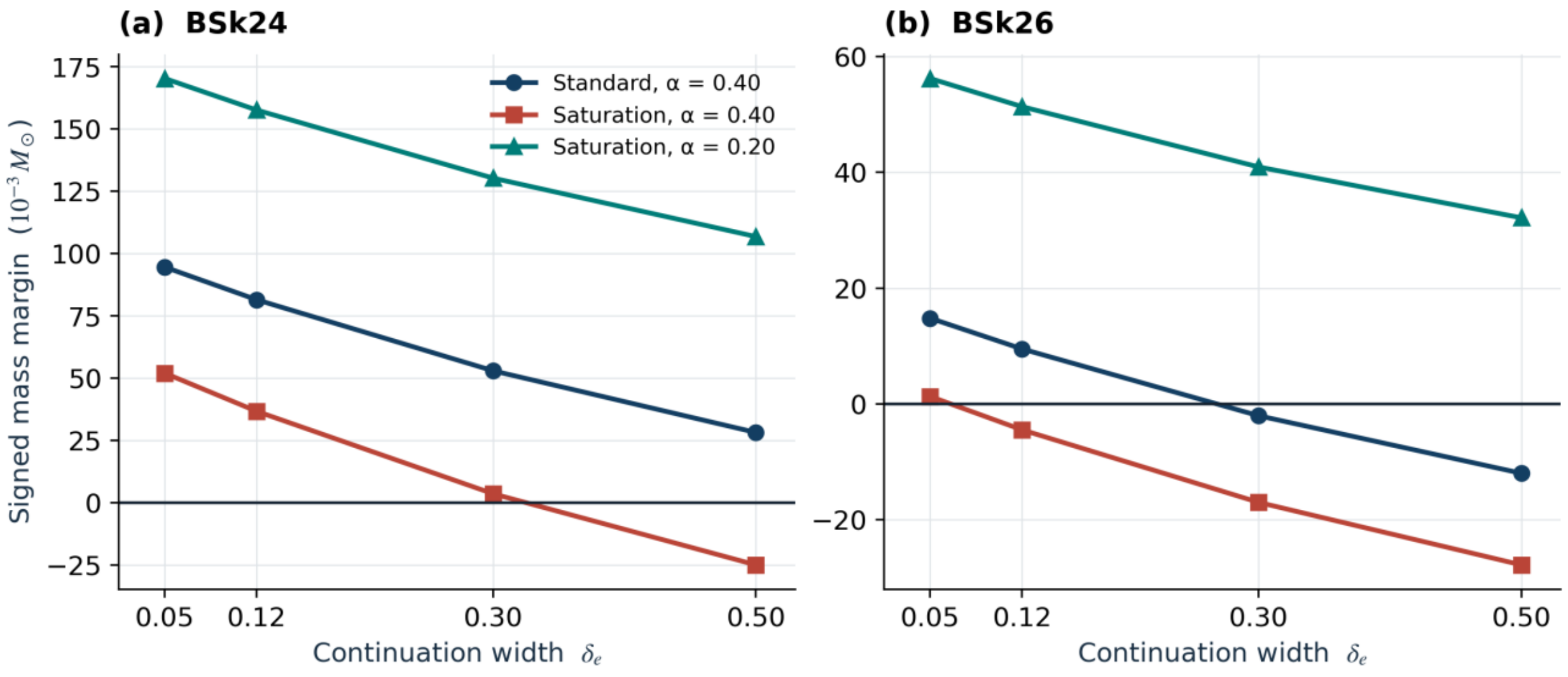

**Figure 3. Signed mass margin for exponential corrections at $L = 0.30$. The zero line marks contact. Symbols are sampled widths, and the lines connect them. At saturation onset and $\alpha = 0.40$, BSk26 loses overlap between widths 0.05 and 0.12. BSk24 loses overlap between 0.30 and 0.50.**

Figure 3 shows why the continuation width matters even at fixed join density. A wider transition keeps the sound speed closer to its value at the join over more of the star. At the standard BSk24 onset, the overlap narrows from 0.09455 to $0.02816\,M_\odot$ as $\delta e$ grows from 0.05 to 0.50. The archive gives the individual widths and the higher-onset controls.

### 7.6 Alternative continuations and charge profiles

We also applied a nonmonotone continuation on the BSk24 common join by adding $0.76\,t\exp(-t)$ to $dP/dE$ with $s = 1/3$ and $\delta_e = 0.12$. Its maximum sound-speed ratios are $0.74778$ and $0.71206$, with zero-mode masses of $2.19465$ and $2.31713\,M_\odot$ for the neutral and $\alpha = 0.40$ models. Both preserve the reference configurations.

For the quadratic BSk24 control, the Maxwell source is $\beta x_\star^2 e^2/\sqrt{f}$. Fitting both reference radii and the linear model's heavier-anchor charge ratio $\chi = 0.480075$ gives $\beta = 0.17620855$, $A = 0.23715678$ and $B = -0.34383266$. At $s = 0.30,0.65,1.00$ the largest sampled masses with density decreasing outwards are $2.19805$, $2.42560$ and $3.05785\,M_\odot$. Their fundamental $\Omega^2$ values are $0.22033$, $0.19505$ and 0.02765. The leading pressure curvature in Eq. (8) approaches zero as the electric force balances gravity at the center. The monotone branch ends before a detected radial zero, so Eq. (17) does not define a compensation threshold for these sequences.

### 7.7 Radius predictions away from the fitted masses

For the standard pairs in Table 4, we compare radii at equal gravitational mass along the common ascending branch. Define $\Delta R(M) = R_C(M) - R_N(M)$. The largest absolute differences between the fitted masses are $57.8$ m near $1.808\,M_\odot$ for BSk24 and $70.8$ m near $1.847\,M_\odot$ for BSk26. In both cases, the charged radius is smaller there. Above the heavier anchor, the sign reverses. From $1.20\,M_\odot$ to the lower of the two radial limits, the largest absolute differences occur at that limit (392 and $327$ m). The common limiting mass thus conceals a larger difference in radius near the end of the branch.

To test the dependence on calibration, we move the targets to $1.50$ and $2.00\,M_\odot$ and refit only $A, B$. We deliberately keep the original common join, width and both slopes. At $1.80\,M_\odot$ the residual amplitude falls by nearly half. At $2.12\,M_\odot$ it approximately doubles. The charged limiting mass now exceeds the neutral one by $0.0123\,M_\odot$ for BSk24 and $0.0171\,M_\odot$ for BSk26. Maintaining simultaneous agreement requires retuning the extension. Table 7 quantifies the residuals at four test masses. Figure 4 shows their variation over the common mass range and the increase in the separation near the limiting configurations.

**Table 7. Directly integrated radius differences in *meters* at four masses excluded from both fits. The shifted fit keeps the original high-density continuation parameters.**

| EOS | Targets | $\mathbf{1.20}\,M_\odot$ | $\mathbf{1.60}\,M_\odot$ | $\mathbf{1.80}\,M_\odot$ | $\mathbf{2.12}\,M_\odot$ |
| --- | --- | --- | --- | --- | --- |
| BSk24 | Original | **+74.4** | **−39.6** | **−57.8** | **+33.9** |
| BSk24 | Shifted | **+90.6** | **−17.7** | **−31.7** | **+71.8** |
| BSk26 | Original | **+74.4** | **−43.4** | **−69.6** | **+72.6** |
| BSk26 | Shifted | **+88.7** | **−18.8** | **−36.7** | **+139.9** |

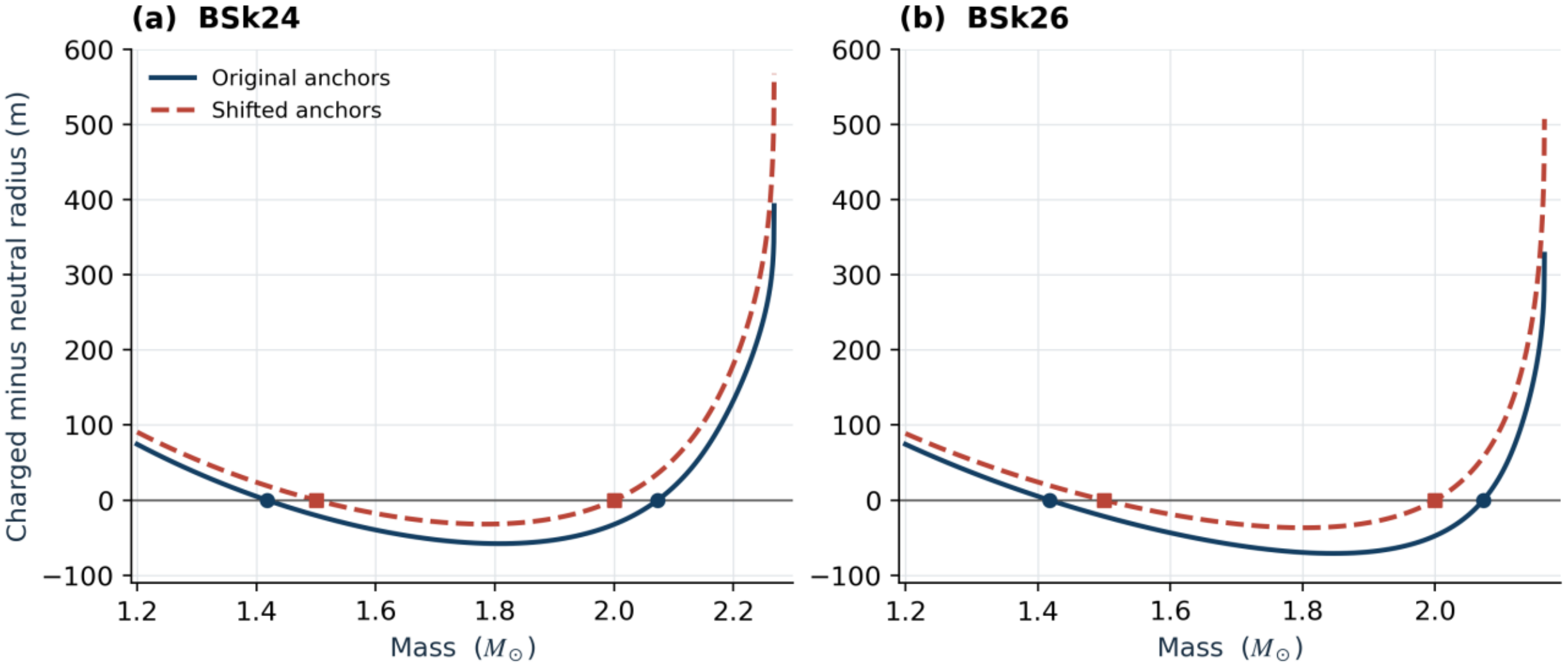

**Figure 4. Radius residuals for the standard $\alpha = 0.40$ pairs and the displaced calibration points. Circles and squares mark the two fits. Each curve terminates at the lower limiting mass of its pair. The abrupt rise reflects the flattening of the mass curve near the neutral maximum.**

## 7.8 Pressure contacts for calibrated nuclear models

The two unmodified neutral parents fail the joint pressure test in Section 6. We therefore calibrate four neutral pressure laws [9] before adding charge. The target fraction $\tau$ selects a pressure between the lower and upper edges $P_-$ and $P_+$ at each baryon density. We set

$$P_\tau = P_- + \tau(P_+ - P_-), \qquad P_N(e) = P_{\mathrm{BSk}}(e)\exp[W(e)(u + v_1 \ln e)]. \tag{24}$$

The window $W$ equals unity across the tested band and vanishes below $e = 0.40$ and above $e = 3.50$. We estimate $u, v_1$ by least squares in log pressure on the original baryon-density grid. We then recompute the baryon density from the first law and derive both reference radii from the resulting neutral sequence. Equation (D1) in Appendix D defines the window. Archived Table R20 lists the coefficients. These phenomenological modifications preserve the outer crust and recover the original high-density pressure before the continuation. The modified barotropes do not specify a microscopic composition.

For each calibrated law, the charge correction begins at its own saturation point ($S$). Below that point, the two pressures coincide. We fit the two masses and radii and impose zero lower-edge clearance to find $\alpha_P$. The contact depends on the pressure fit below the joint. The continuation determines whether both members can reach a common zero-mode mass at that contact.

Table 8 lists the twelve calibrations. Figure 5 shows the pressure contacts. At $\alpha = 0.20$ the $S$ pairs have clearances of $0.126$–$0.346\,\mathrm{MeV\,fm^{-3}}$ and require $s_N = 0.418$–$0.471$ at $s_C = 0.30$ and $\delta e = 0.12$.

Pressure contact occurs at $1.631$–$1.775\, n_{\text{sat}}$. Eleven of the twelve contacts permit a common radial limit under the same slope and width choices.

A separate saturation check uses the interval $2.7 < P_{33} < 4.4$ inferred by Fortin et al. [30, Eq. (2)] from Hebeler et al. [29], where $P_{33} = P(n_{\text{sat}})/(10^{33}\ \text{dyn cm}^{-2})$. Ten calibrations fall inside. The upper BSk24 and BSk26 targets exceed the upper endpoint by $0.021$ and $0.158$, respectively. Both stars in each pair share this pressure. Imposing the additional interval would remove these targets even at zero charge, including the BSk26 exception below.

**Table 8. Saturation-onset models. Radii in km refer to the neutral targets at $1.418$ and $2.073\, M_\odot$. The last two columns use $s_C = 0.30$ and $\delta e = 0.12$. A dash marks a formal slope above unity.**

| Parent | $\tau$ | $R_1$ | $R_2$ | $P_{33}$ | $\alpha_P$ | $s_N$ | $M_0/M_\odot$ |
| --- | --- | --- | --- | --- | --- | --- | --- |
| BSk22 | 0.35 | 11.736 | 11.398 | 4.059 | 0.2895 | 0.5884 | 2.1807 |
| BSk22 | 0.50 | 11.898 | 11.504 | 4.227 | 0.3461 | 0.7192 | 2.2094 |
| BSk22 | 0.65 | 12.062 | 11.613 | 4.397 | 0.3876 | 0.8374 | 2.2385 |
| BSk24 | 0.35 | 11.734 | 11.438 | 4.081 | 0.3051 | 0.6093 | 2.2007 |
| BSk24 | 0.50 | 11.898 | 11.542 | 4.250 | 0.3582 | 0.7353 | 2.2309 |
| BSk24 | 0.65 | 12.065 | 11.648 | 4.421 | 0.3980 | 0.8507 | 2.2612 |
| BSk25 | 0.35 | 11.666 | 11.276 | 4.039 | 0.3208 | 0.6849 | 2.1730 |
| BSk25 | 0.50 | 11.829 | 11.379 | 4.206 | 0.3720 | 0.8205 | 2.1996 |
| BSk25 | 0.65 | 11.995 | 11.485 | 4.375 | 0.4109 | 0.9415 | 2.2268 |
| BSk26 | 0.35 | 11.762 | 10.952 | 4.208 | 0.3273 | 0.7914 | 2.1486 |
| BSk26 | 0.50 | 11.945 | 11.056 | 4.382 | 0.3828 | 0.9765 | 2.1709 |
| BSk26 | 0.65 | 12.131 | 11.163 | 4.558 | 0.4233 | 1.1375 | — |

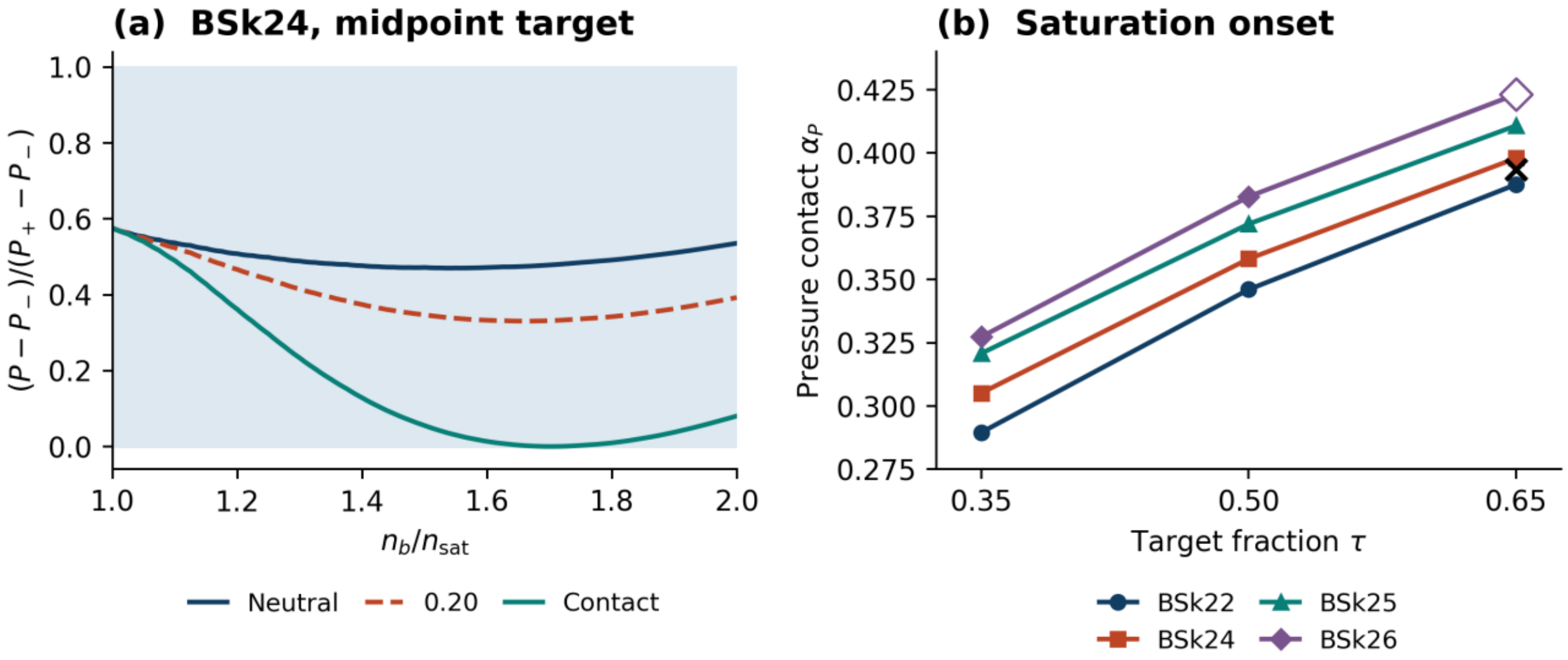

**Figure 5. (a) Pressure within the band for the midpoint BSk24 calibration. (b) Pressure contacts across the twelve targets. For BSk26 at $\tau = 0.65$ the cross marks the neutral causal ceiling along the $s_C = 0.30$, $\delta e = 0.12$ sequence. The open diamond marks its pressure contact.**

Changing $\tau$ from $0.35$ to $0.65$ increases $\alpha_P$ by $0.090$–$0.098$ across the four parents. In the BSk24 midpoint case, the neutral taper and charged correction width move contact over $0.3460$–$0.3682$ (Table 15). Refitting the four reference-mass combinations gives $0.3492$–$0.3685$ (Table 16). These are changes in the fitted pressure law. Varying the continuation above both centers leaves $\alpha_P$ unchanged.

In the separate fixed-onset $B$ comparison, 42 of 56 prescribed trials have nonnegative clearance. The near-edge BSk25 case changes sign under the perturbation in Appendix E. Doubling the pointwise half-width admits all 56. None of these counts has a probability interpretation.

## 7.9 Which constraint intervenes first?

We follow each fit from zero charge to its pressure contact in 12 equal steps of $\alpha^2$. The two anchor modes remain positive, the smallest singular value of the normalized radius Jacobian exceeds 0.031, and both pressure laws remain inside the selected band at the sampled interior points. The lower clearance of the charged star is nonincreasing to numerical precision. At $\delta e = 0.12$, $H(0.30)$ decreases along every sampled branch. Only BSk26 at $\tau = 0.65$ changes sign before pressure contact (Figure 6a).

For the upper BSk26 target, $H(0.30)$ changes sign between $\alpha = 0.38639$ and $0.40525$. Refining the neutral slope condition gives $s_N = 1$ at $\alpha = 0.39346$, $M_0 = 2.17892\,M_\odot$ and $g_P = 0.1261\,\mathrm{MeV\,fm^{-3}}$. At pressure contact, $\alpha_P = 0.42327$, the formal neutral slope has risen to $1.13753$. These results apply to the specified charged slope. The two-radius fit alone does not impose that choice.

At the same contact, decreasing $s_C$ to $0.20$ gives $s_N = 0.96738$ and $M_0 = 2.17544\,M_\odot$ with 720 elements. The largest charged slope on the matched branch is $s_C^* = 0.21959$ (Figure 6b). An interior test at $\alpha = 0.420$ avoids any ambiguity in defining a numerical contact. Its clearance is $0.04878\,\mathrm{MeV\,fm^{-3}}$. The required neutral slope is $1.12130$ at $s_C = 0.30$ and $0.95302$ at $s_C = 0.20$. The latter pair has a common radial limit of $2.17392\,M_\odot$.

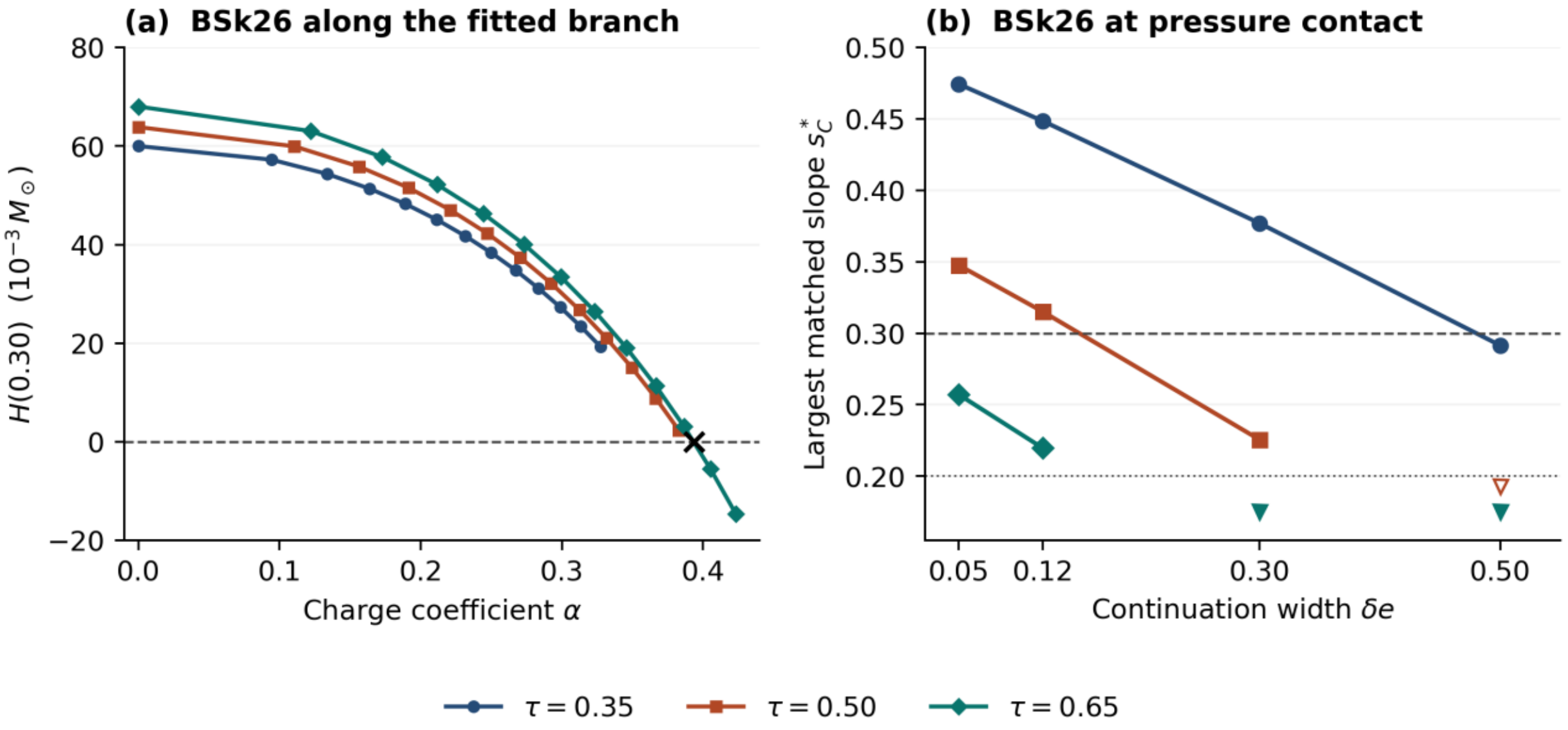

**Figure 6. (a) BSk26 mass margin at $\delta e = 0.12$ along each pressure fit up to contact. The cross marks the refined zero for the upper target. (b) Largest matched charged slope at pressure contact. Downward triangles indicate no match in $[0.20,1]$ and are offset vertically for visibility. The dashed and dotted lines show the two slope floors.**

We then vary both slopes at each pressure contact. The lower bounds $0.20$ and $0.30$ bracket the BSk26 critical slope and specify two levels of permitted softening. Neither follows from a microscopic lower bound. The width $\delta e$ sets how quickly the slope approaches its asymptote. We vary it by a factor of ten while keeping the join fixed. This changes how much of the core samples the asymptotic derivative.

For each of the 48 target–width combinations, we evaluate each branch at 17 slopes from $0.20$ to $1.00$ in steps of $0.05$. The smallest increase between successive zero-mode masses is $0.00272\,M_\odot$. At equal slope, the charged mass always exceeds the neutral mass by at least $0.0349\,M_\odot$. For each charged slope in Table 9, we bracket and solve for a matching neutral slope within the allowed interval. The counts refer to the recovered continuous branches. A disconnected branch or a reversal between samples could escape this test.

**Table 9. Number of matched pressure contacts out of twelve at each fixed $s_C$. The neutral slope is fitted up to unity. The last two columns give the range of $H(0.30)$ in $10^{-3}\,M_\odot$.**

| $\delta e$ | $s_C = 0.20$ | 0.25 | 0.30 | 0.35 | 0.40 | Min. | Max. |
|---|---|---|---|---|---|---|---|
| 0.05 | 12 | 12 | 11 | 10 | 9 | −8.37 | +84.12 |
| 0.12 | 12 | 11 | 11 | 9 | 8 | −14.65 | +74.59 |
| 0.30 | 11 | 10 | 9 | 7 | 5 | −28.31 | +53.96 |
| 0.50 | 9 | 7 | 5 | 4 | 3 | −40.15 | +37.17 |

At $L = 0.20$ the number of contacts with at least one recovered match falls from twelve to nine as the width grows from $0.05$ to $0.50$. At $L = 0.30$ it falls from eleven to five. For midpoint BSk26, $H(0.30)$ changes from $+0.00236\,M_\odot$ at width $0.12$ to $-0.00986\,M_\odot$ at $0.30$. Both signs persist at 720 elements. Midpoint BSk24 retains a positive margin across all four widths. For upper-target BSk26, even $L = 0.20$ leaves a gap of $0.0125\,M_\odot$ at width $0.30$. Thus, relaxing the slope floor can restore a match only for sufficiently narrow transitions in this example.

If the separate saturation criterion of Refs. [29, 30] is imposed as well, all ten retained targets match at the baseline width and $L = 0.30$. At width $0.50$, only five of those ten match at the same floor. The width dependence survives the additional screen, whereas the single early crossing in Figure 6a belongs to a target that fails that screen.

## 7.10 Radius predictions and the perturbation law

We recompute both radii at four masses excluded from the fits for the eleven baseline contacts. Table 14 gives the differences. At $1.20$, $1.60$, $1.80$ and $2.12\,M_\odot$, the largest absolute differences across targets are $97.9$, $51.3$, $82.3$ and $80.4$ m, respectively. At the paired radial limits, charged stars are $213$–$470$ m larger. The limit is marginally stable. Its radius cannot be inferred by treating the selected intermediate masses as a bound on the full sequence.

The equality of limiting masses also depends on the assumed response to compression. We retain the baseline equilibrium profiles and the shell-charge constraint but increase only the adiabatic derivative in Eq. (18) by the bounded perturbation in Appendix C. With no retuning, the charged minus neutral zero-mode mass changes from within $1.2 \times 10^{-6}\,M_\odot$ of zero in the shooting calculation to $+0.00059$–$+0.00111\,M_\odot$ at strength $0.10$. At strength $0.20$, the interval spans $-0.00123$ to $+0.00035\,M_\odot$. The zero moves to a higher central density on both branches. The mass may decrease if the new zero lies beyond the equilibrium maximum. The test separates the mechanical response from a microscopic reaction model [31].

## 7.11 Mass support and the sound-speed ceiling

For the twelve $S$ pairs at $\alpha = 0.20$, the common zero-mode masses range from $2.1212$ to $2.1708\,M_\odot$. Three BSk26 cases and the lower BSk25 target fall below $2.142\,M_\odot$, the upper end of the quoted mass interval for J0740+6620. We use that endpoint only to assess sensitivity. The eleven baseline pressure contacts span $2.1486$ to $2.2612\,M_\odot$. The largest sampled $dP/dE$ through their radial zeros is $0.9765$.

Romani et al. [34] find $2.35 \pm 0.11\,M_\odot$ for PSR J0952−0607. None of the eleven baseline contacts reaches the central value. Only the upper BSk24 target reaches $2.24\,M_\odot$ and that target fails the additional saturation check. The baseline masses are static radial limits. They cannot directly exclude the rapidly rotating pulsar or determine its charge. Romani et al. [34] also infer lower limits for the maximum mass of a nonrotating neutron star from their pulsar sample using rotation corrections based on assumed radii. The limits are $2.27\,M_\odot$ at $1\sigma$ and $2.12\,M_\odot$ at $3\sigma$ confidence. The eleven baseline common radial limits are below the former and above the latter. This comparison indicates tension with the stronger inferred bound if the conventional neutron-star rotation corrections are adopted. Application to the charged sequences would require an appropriate rotating Einstein–Maxwell model and a consistent observational likelihood.

# 8 Physical interpretation

## 8.1 Electrochemical support and the weak-charge limit

The eleven baseline charged stars at their radial limits carry $1.39 \times 10^{20}$–$1.97 \times 10^{20}\ \mathrm{C}$, using $\chi M_{\mathrm{SI}}\sqrt{4\pi\epsilon_0 G}$. At these charges, a fluid pressure balance alone cannot establish equilibrium for each mobile species [12].

The original BSk24 charged endpoint has $E_R = 1.296 \times 10^{22}\ \mathrm{V\,m^{-1}}$, about 9,820 times the Schwinger field $E_S = 1.32 \times 10^{18}\ \mathrm{V\,m^{-1}}$ [35]. At $\alpha = 0.025$ and $\tau = 0.50$ the $B$ solutions give $E_R/E_S = 653.1$, $652.1$, $662.9$ and $702.9$ for BSk22, BSk24, BSk25 and BSk26, respectively, at the charged radial zero. A discharge rate would also require the available states, plasma and boundary conditions.

For a freely diffusing species of charge $q_i$ in static, cold electrochemical equilibrium, the redshifted chemical potential and electric potential obey $e^{\psi}\mu_i + q_i\Phi = \mathrm{constant}$, with $\Phi$ measured relative to infinity [36, 37]. In SI units, the potential difference follows from the local field and proper radial distance,

$$\Phi(0) - \Phi(R) = \int_0^R \frac{e^{\psi} Q_{\mathrm{SI}}(r)}{4\pi\epsilon_0 r^2 \sqrt{f(r)}}\, dr. \tag{25}$$

In the $B$ comparison at $\alpha = 0.20$ all twelve modified pairs have positive clearance. Their charged $2.073\,M_\odot$ stars require a potential drop of $3.62$–$3.92 \times 10^{25}\ \mathrm{V}$. A singly charged carrier in diffusive equilibrium across the connected interior would need the same numerical variation in electronvolts. Even $1\ \mathrm{GeV}$ falls short by more than sixteen orders of magnitude. The argument does not apply across an impermeable interface. A confined core field with compensating electronic charge [37] can coexist with a neutral exterior.

For a contrasting scale, we consider a thin, isothermal, fully ionized hydrogen atmosphere with equal electron and proton density scale heights. The local gravitational acceleration is $g_R = GM_{\mathrm{SI}}/\left(R^2\sqrt{1 - 2C}\right)$ in the weak-charge limit. Balancing the two species gives $2e_{\mathrm{el}}E_R = \left(m_p - m_e\right)g_R$ [6]. The equivalent enclosed charge is $232 - 240\ \mathrm{C}$ at the heavier anchor. This mechanism supports a small charge separation in an ideal layer. It does not determine the interior charge profile or the net charge beyond an external screening layer.

Using the neutral charge integral in Appendix F, we find $\alpha = (5.11 – 5.16) \times 10^{-19}$ at this atmospheric scale. The absolute fixed-radius redshift change is below $7 \times 10^{-38}$. At $E_S$ it is about $3.3 \times 10^{-10}$. The small-charge fits imply a slope change of order $10^{-9}$ even at $E_S$. These estimates separate the formal pressure boundary from the charge a simple atmospheric model could maintain.

## 8.2 Rotation, light propagation and radial stability

To estimate the scale of rotation, the slow-rotation surface-shape fit of AlGendy and Morsink [38] gives an equator-to-pole difference of approximately $R_{\mathrm{eq}}(0.788 - 1.030\,C)(2\pi\nu)^2 R_{\mathrm{eq}}^3/(GM)$. Using the neutral BSk24 anchor radii as estimates of $R_{\mathrm{eq}}$ gives $0.10$ km at $174$ Hz and $0.20$ km at $346$ Hz. The medians in Table 1 give $0.13$ and $0.14$ km for J0614−3329 and J0030+0451. The scale is comparable to small EOS or charge-driven changes in radius. The fit estimates the oblateness of an uncharged rotating model. In particular, the equator-to-pole difference is distinct from the correction to the spherical radius at fixed mass.

The exterior ray effect can be computed independently of the change in shape. For a static spherical vacuum exterior, a tangential ray has impact parameter $b_\gamma = R/\sqrt{f(R)}$. The total angular sweep is given by Eq. (26).

$$\Delta\varphi = \int_R^\infty \frac{b_\gamma}{r^2\sqrt{1 - \frac{b_\gamma{}^2 f(r)}{r^2}}}\, dr. \tag{26}$$

Numerical integration gives neutral-to-charged changes from $118.97^\circ$ to $118.08^\circ$ and from $153.38^\circ$ to $148.20^\circ$ at the two BSk24 anchors. The impact parameters decrease by $0.41\,\%$ and $1.43\,\%$, respectively. These calculations isolate the change in ray bending at the same mass and radius. They do not predict a bias in a fitted NICER radius. Charge inference would require relativistic pulse profiles computed for charged rotating stars. Published joint samples preserve covariance for their original models, and removing the sampling priors would address only one part of constructing such a likelihood.

Current pulse-profile analyses infer the equatorial radii of rotating pulsars under a different exterior model. Their marginal radius intervals cannot be applied as uncertainties on $\Delta R$ at a radial limit. For the present families, an additional radius near the middle of the fitted interval changes little between charged and neutral fits. A heavier star samples more of the continuation, where the separation can be larger. Whether that separation is observable depends on the mass, spin, emission law, exterior propagation and a mechanism capable of supporting the charge.

Our radial modes neglect crustal shear and impose zero charge transport relative to the fluid. Elastic stresses would require traction matching. The adiabatic response test in Section 7.10 retains the charge constraint and changes the pressure perturbation only.

At a radial zero, the mode period diverges. A finite redistribution time, even one much longer than a typical stellar dynamical time, cannot ensure frozen charge arbitrarily close to that point. The quoted thresholds take the limit of vanishing relative charge transport before the limit $\Omega \to 0$. A finite-conductivity threshold requires a separate transport calculation. A relativistic transport treatment [36] illustrates how a stationary charge distribution can be constrained by matter and field gradients.

A first-order transition permits a density jump at a common pressure. If the transition density lies above both anchor centers, it can preserve the matched configurations while changing the stability sequence and possibly creating a disconnected stable branch. The radial interface conditions depend on whether phase conversion is slow or fast on the oscillation timescale [39]. For a charged interface, the electromagnetic junction conditions and any surface charge must also be specified. The examples in Section 7 and archived Appendix D use smooth barotropes, and their ranges do not cover discontinuous transitions.

At equal mass and radius, the eleven baseline charged contacts have smaller $I/(MR^2)$ by $3.11$–$6.70\%$ at the light anchor and $3.20$–$6.35\%$ at the heavy anchor (Table 17 and Appendix F). At $\alpha = 0.20$ the reductions are $1.47$–$1.74\%$. The first-order calculation assumes rigid corotation and no imposed field [40, 41]. It gives no second-order correction to the maximum mass.

## 8.3 Which tidal response is being measured?

The relativistic neutral quadrupole calculation with Schwarzschild matching [42] gives $R_{1.4} = 11.67$–$12.14\,\mathrm{km}$ and $\Lambda_{1.4} = 290$–$370$ for the twelve modified barotropes. The unmodified BSk24 and BSk26 values are $521$ and $325$. These values and the steep composite value of $520$ lie inside the approximate $70$–$580$ interval of the low-spin common-EOS analysis of GW170817 [43]. The bounded composite gives $581.3$, above the quoted upper endpoint by $1.3$. This interval is specific to the neutral inference.

For the Newtonian $n = 1$ test, potential matching gives $k_2^{\mathrm{N}} = [(15 - \pi^2)/(2\pi^2)](1 - \alpha\beta_{\mathrm{ext}})/(1 - \alpha^2)$, where $\beta_{\mathrm{ext}}$ is the companion charge-to-mass ratio. The Newtonian forces cancel at $\alpha\beta_{\mathrm{ext}} = 1$. Archived Appendix J gives the derivation. Relativistic tides require a separate calculation [44].

Leaker, Pitre and Poisson [44] impose force balance with a charged companion. The charge prescription and forcing differ from those used here. A relativistic prediction for the nuclear models would require coupled gravitational and electromagnetic perturbations, a current response and exterior multipole matching.

# 9 Conclusions

Whether pressure contact or the causal ceiling intervenes first depends on the allowed pressure laws. For the upper BSk26 target at width $0.12$, the neutral derivative reaches unity at $\alpha = 0.39346$ when $s_C = 0.30$. A charged slope of $0.20$ permits a match up to the fitted pressure contact near $0.423$. A larger width of $0.30$ precludes that match on the sampled branches. The target also exceeds an alternative saturation-pressure interval. The numerical thresholds are therefore conditional on both the pressure calibration and the continuation.

Changing the width from $0.05$ to $0.50$ reduces the number of matched contacts from eleven to five for a slope floor of $0.30$, and from twelve to nine for a floor of $0.20$. A shared limiting mass does not fix the limiting radius. The eleven baseline pairs differ by less than $0.10\,\mathrm{km}$ at four additional masses and by up to $0.47\,\mathrm{km}$ at their radial limits. The corotating moments of inertia also differ at equal mass and radius.

The calculation isolates a degeneracy in a one-fluid inverse problem. It uses synthetic radii, a specified matter response and frozen shell charge. A charged self-bound benchmark retains an unexplained discrepancy at $\alpha = 0.70$. The large charges in the matched models require electrochemical potential differences far beyond ordinary freely diffusing matter on the adopted energy scale. Their astrophysical relevance depends on a mechanism for confinement or screening. We infer no pulsar charge or universal upper bound.

## Declaration of competing interest

The authors declare no conflicts of interest.

**Data Availability**

The data used in this paper are available upon request from the authors.

**Acknowledgments**

The authors extend their appreciation to the Deanship of Scientific Research at Northern Border University, Arar, KSA for funding this research work through the project number "NBU-FFR-2027-1266-xx.

# References

[1] J. R. Oppenheimer and G. M. Volkoff, "On massive neutron cores," Phys. Rev. **55**, 374 (1939). https://doi.org/10.1103/PhysRev.55.374

[2] J. D. Bekenstein, "Hydrostatic equilibrium and gravitational collapse of relativistic charged fluid balls," Phys. Rev. D **4**, 2185 (1971). https://doi.org/10.1103/PhysRevD.4.2185

[3] C. A. Raithel and E. R. Most, "Tidal deformability doppelgänger: Implications of a low-density phase transition in the neutron star equation of state," Phys. Rev. D 108, 023010 (2023). https://doi.org/10.1103/PhysRevD.108.023010

[4] J. S. Read, B. D. Lackey, B. J. Owen, and J. L. Friedman, "Constraints on a phenomenologically parametrized neutron-star equation of state," Phys. Rev. D **79**, 124032 (2009). https://doi.org/10.1103/PhysRevD.79.124032

[5] M. F. O'Boyle, C. Markakis, N. Stergioulas, and J. S. Read, "Parametrized equation of state for neutron star matter with continuous sound speed," Phys. Rev. D **102**, 083027 (2020). https://doi.org/10.1103/PhysRevD.102.083027

[6] J. Bally and E. R. Harrison, "The electrically polarized universe," Astrophys. J. 220, 743–744 (1978). https://doi.org/10.1086/155961

[7] T. Salmi et al., "The radius of the high-mass pulsar PSR J0740+6620 with 3.6 yr of NICER data," Astrophys. J. **974**, 294 (2024). https://doi.org/10.3847/1538-4357/ad5f1f

[8] D. Choudhury et al., "A NICER view of the nearest and brightest millisecond pulsar: PSR J0437−4715," Astrophys. J. Lett. **971**, L20 (2024). https://doi.org/10.3847/2041-8213/ad5a6f

[9] J. M. Pearson et al., "Unified equations of state for cold non-accreting neutron stars with Brussels–Montreal functionals. I. Role of symmetry energy," MNRAS 481, 2994–3026 (2018). https://doi.org/10.1093/mnras/sty2413

[10] C. Drischler, S. Han, J. M. Lattimer, M. Prakash, S. Reddy, and T. Zhao, "Limiting masses and radii of neutron stars and their implications," Phys. Rev. C 103, 045808 (2021). https://doi.org/10.1103/PhysRevC.103.045808

[11] R. F. Tooper, "General relativistic polytropic fluid spheres," Astrophys. J. **140**, 434 (1964). https://doi.org/10.1086/147939

[12] S. Ray, A. L. Espíndola, M. Malheiro, J. P. S. Lemos, and V. T. Zanchin, "Electrically charged compact stars and formation of charged black holes," Phys. Rev. D **68**, 084004 (2003). https://doi.org/10.1103/PhysRevD.68.084004

[13] J. D. V. Arbañil, J. P. S. Lemos, and V. T. Zanchin, "Polytropic spheres with electric charge: Compact stars, the Oppenheimer–Volkoff and Buchdahl limits, and quasiblack holes," Phys. Rev. D **88**, 084023 (2013). https://doi.org/10.1103/PhysRevD.88.084023

[14] J. D. V. Arbañil and V. T. Zanchin, "Relativistic polytropic spheres with electric charge: Compact stars, compactness and mass bounds, and quasiblack hole configurations," Phys. Rev. D **97**, 104045 (2018). https://doi.org/10.1103/PhysRevD.97.104045

[15] M. I. Nouh, M. M. Foda, and M. S. Aboueisha, "Compact stars with non-uniform relativistic polytrope," Sci. Rep. **14**, 16237 (2024). https://doi.org/10.1038/s41598-024-65973-7

[16] S. Chandrasekhar, "The dynamical instability of gaseous masses approaching the Schwarzschild limit in general relativity," Astrophys. J. 140, 417–433 (1964). https://doi.org/10.1086/147938

[17] I. Glazer, "General relativistic pulsation equation for charged fluids," Ann. Phys. 101, 594–600 (1976). https://doi.org/10.1016/0003-4916(76)90024-5

[18] J. D. V. Arbañil and M. Malheiro, "Equilibrium and stability of charged strange quark stars," Phys. Rev. D **92**, 084009 (2015). https://doi.org/10.1103/PhysRevD.92.084009

[19] A. D. D. Masa, J. P. S. Lemos, and V. T. Zanchin, "Stability of electrically charged stars, regular black holes, quasiblack holes, and quasinonblack holes," Phys. Rev. D **107**, 064053 (2023). https://doi.org/10.1103/PhysRevD.107.064053

[20] A. Brillante and I. N. Mishustin, "Radial oscillations of neutral and charged hybrid stars," EPL 105, 39001 (2014). https://doi.org/10.1209/0295-5075/105/39001

[21] R. P. Negreiros, F. Weber, M. Malheiro, and V. Usov, "Electrically charged strange quark stars," Phys. Rev. D 80, 083006 (2009). https://doi.org/10.1103/PhysRevD.80.083006

[22] C. E. Rhoades, Jr. and R. Ruffini, "Maximum mass of a neutron star," Phys. Rev. Lett. 32, 324–327 (1974). https://doi.org/10.1103/PhysRevLett.32.324

[23] M. I. Nouh, S. H. El-Essawy, M. M. Foda, and M. S. Aboueisha, "Stochastic analysis of compact stars under composite polytropes," Sci. Rep. 16, 17858 (2026). https://doi.org/10.1038/s41598-026-53379-6

[24] P. Virtanen et al., "SciPy 1.0: Fundamental algorithms for scientific computing in Python," Nat. Methods **17**, 261–272 (2020). https://doi.org/10.1038/s41592-019-0686-2

[25] E. Hairer, S. P. Nørsett, and G. Wanner, *Solving Ordinary Differential Equations I: Nonstiff Problems*, 2nd ed. (Springer, Berlin, 1993). https://doi.org/10.1007/978-3-540-78862-1

[26] L. Mauviard et al., "A NICER view of the 1.4 solar-mass edge-on pulsar PSR J0614−3329," Astrophys. J. **995**, 60 (2025). https://doi.org/10.3847/1538-4357/ae145d

[27] Y. Kini et al., "A NICER view of PSR J0030+0451: Updated constraints from 6 yr of NICER observations," Astrophys. J. 1005, 201 (2026). https://doi.org/10.3847/1538-4357/ae733e

[28] L. Mauviard et al., "Data and reproduction package for A NICER view of the 1.4 solar-mass edge-on pulsar PSR J0614−3329," Zenodo, version 2 (2025). https://doi.org/10.5281/zenodo.17380576

[29] K. Hebeler, J. M. Lattimer, C. J. Pethick, and A. Schwenk, "Equation of state and neutron star properties constrained by nuclear physics and observation," Astrophys. J. 773, 11 (2013). https://doi.org/10.1088/0004-637X/773/1/11

[30] M. Fortin, J. L. Zdunik, P. Haensel, and M. Bejger, "Neutron stars with hyperon cores: Stellar radii and equation of state near nuclear density," Astron. Astrophys. 576, A68 (2015). https://doi.org/10.1051/0004-6361/201424800

[31] M. O. Canullan-Pascual, G. Lugones, M. G. Orsaria, and I. F. Ranea-Sandoval, "Neutron star stability beyond the mass peak: Assessing the role of out-of-equilibrium perturbations," Astrophys. J. 989, 135 (2025). https://doi.org/10.3847/1538-4357/adf107

[32] P. Haensel and A. Y. Potekhin, "Analytical representations of unified equations of state of neutron-star matter," Astron. Astrophys. **428**, 191 (2004). https://doi.org/10.1051/0004-6361:20041722

[33] F. Douchin and P. Haensel, "A unified equation of state of dense matter and neutron star structure," Astron. Astrophys. **380**, 151 (2001). https://doi.org/10.1051/0004-6361:20011402

[34] R. W. Romani et al., "PSR J0952−0607: Tightening a record-high neutron star mass," Astrophys. J. 996, 101 (2026). https://doi.org/10.3847/1538-4357/ae28c5

[35] J. Schwinger, "On gauge invariance and vacuum polarization," Phys. Rev. **82**, 664 (1951). https://doi.org/10.1103/PhysRev.82.664

[36] L. Gavassino, "Thermoelectric conduction in general relativity: A causal, stable, and well-posed theory," Phys. Rev. Lett. 136, 121402 (2026). https://doi.org/10.1103/b2k6-thdy

[37] R. Belvedere, D. Pugliese, J. A. Rueda, R. Ruffini, and S.-S. Xue, "Neutron star equilibrium configurations within a fully relativistic theory with strong, weak, electromagnetic, and gravitational interactions," Nucl. Phys. A 883, 1–24 (2012). https://doi.org/10.1016/j.nuclphysa.2012.02.018

[38] M. AlGendy and S. M. Morsink, "Universality of the acceleration due to gravity on the surface of a rapidly rotating neutron star," Astrophys. J. 791, 78 (2014). https://doi.org/10.1088/0004-637X/791/2/78

[39] J. P. Pereira, C. V. Flores, and G. Lugones, "Phase transition effects on the dynamical stability of hybrid neutron stars," Astrophys. J. 860, 12 (2018). https://doi.org/10.3847/1538-4357/aabfbf

[40] R. N. Tiwari, J. R. Rao, and R. R. Kanakamedala, "Slowly rotating charged fluid spheres in general relativity," Phys. Rev. D 34, 327 (1986). https://doi.org/10.1103/PhysRevD.34.327

[41] J. B. Hartle, "Slowly rotating relativistic stars. I. Equations of structure," Astrophys. J. 150, 1005 (1967). https://doi.org/10.1086/149400

[42] T. Hinderer, "Tidal Love numbers of neutron stars," Astrophys. J. 677, 1216–1220 (2008), and erratum, Astrophys. J. 697, 964 (2009). https://doi.org/10.1086/533487

[43] B. P. Abbott et al., "GW170817: Measurements of neutron star radii and equation of state," Phys. Rev. Lett. 121, 161101 (2018). https://doi.org/10.1103/PhysRevLett.121.161101

[44] V. Leaker, T. Pitre, and E. Poisson, "Tidally induced multipole moments of a charged material body," Phys. Rev. D 111, 084028 (2025). https://doi.org/10.1103/PhysRevD.111.084028

[45] A. Prša et al., "Nominal values for selected solar and planetary quantities: IAU 2015 Resolution B3," Astron. J. 152, 41 (2016). https://doi.org/10.3847/0004-6256/152/2/41

# Appendix A. Computational sequence

1. For the nuclear fits, choose the neutral parent and reconstruct baryon density with the normalization in Section 6. For the constrained family, apply Eq. (24) before solving for either reference star.

2. Find the neutral central densities at the two reference masses. At fixed $\alpha$, solve for $A, B$ and the two charged central densities by matching both masses and radii. Test the mode sign at the anchors and the pressure derivative through the common join.

3. Integrate the regular surface variable, charge, mass and potential from the center to zero pressure. Match to the exterior, recover dimensional quantities and verify the mass identity. The composite convergence tests are in archived Appendix G.

4. Continue the pressure above the join with Eq. (22). At each slope, find the first detected zero of the lowest eigenvalue. For the constrained grid, solve the two simultaneous equations described in Section 7.8 and check the recovered pair on a finer mesh.

Calculations use $G = 6.67430 \times 10^{-11}\,\mathrm{m^3\,kg^{-1}\,s^{-2}}$, $c = 299\,792\,458\,\mathrm{m\,s^{-1}}$, and the IAU nominal solar mass parameter $GM_{\odot} = 1.3271244 \times 10^{20}\,\mathrm{m^3\,s^{-2}}$ [45]. The solar mass unit is $GM_{\odot}/G$ and its corresponding charge scale is $\sqrt{4\pi\epsilon_0 G}\,GM_\odot/G \simeq 1.7135 \times 10^{20}\ \mathrm{C}$. Quantities quoted from external benchmark papers retain their original conventions. In the $\Gamma = 5/3$ external benchmark, $1\ \mathrm{MeV\,fm^{-3}}$ corresponds to $1.7826619 \times 10^{15}\ \mathrm{kg\,m^{-3}}$.

For the compensation map, step through 14 equally spaced central densities from the join to 11 (BSk24) or 12 (BSk26), stopping at the first negative fundamental eigenvalue on the 100-element scan. Refine the bracket with 180 elements. Interpolate the inverse mass curves using the slopes $0.20,0.225,0.25,0.275,0.30,0.325,0.35,0.40,0.45,0.50,0.60,0.70,0.80,0.90,1.00$. At 480 elements, solve again for both limiting masses defining each margin, then solve simultaneously for central density and slope at contact when bracketed. The direct and interpolated critical slopes differ by less than $8 \times 10^{-5}$ for the tested contacts.

For the charged lower endpoint at slope $0.30$, we also test 16 central densities from unity to one grid step below the root. No earlier nonpositive mode appears. The additional tests cannot exclude a narrow missed crossing. For Figure 4, interpolate radius against mass from 161 central densities per sequence and evaluate the residual at 20,001 masses in each stated range. Table 7 uses fresh central-density solves at the reported masses.

For $S$, follow 13 equally spaced values of $(\alpha/\alpha_P)^2$ from zero to unity. Use the previous fit or a linear extrapolation as the initial guess. At the last four points, perturb $(A, B, e_{c,1}, e_{c,2})$ by $(0.035, -0.025, 0.03, -0.03)$ and repeat. The two solutions differ by less than $3.5 \times 10^{-7}$ per component. Eliminate central densities from the Jacobian of fractional mass and radius errors. Central differences with steps $10^{-4}$ and $5 \times 10^{-5}$ change its smaller radius singular value by less than $0.21\%$. We hold both masses fixed. The scans resolve sampled branches only.

Across the 156 fitted points, the smaller singular value ranges from $0.031$ to $0.060$. The two charged anchor eigenvalues exceed $0.64$ on a 144-element mesh. The charged matter derivative stays positive and below $0.866$ through the join. We record both edges for both stars. The smallest charged lower clearance before the last sample is $0.105\ \mathrm{MeV\,fm^{-3}}$. We solve for $s_N$ along all twelve paths at $s_C = 0.30$. At the upper BSk26 target, it rises from $0.9705$ to $1.0517$ across the bracket in Section 7.9. With $s_C = 0.20$ the required slope stays below unity at all thirteen points on that path. Table 10 summarizes the numerical settings used in the structural control survey and identifies the sections in which each parameter is applied.

**Table 10. Parameters of the structural controls. The calibrated families use the settings in Sections 7.8–7.10 and Appendix D.**

| Quantity | Values used | Section |
| --- | --- | --- |
| Reference masses | 1.418 and $2.073\,M_\odot$, with EOS-specific neutral radii | 5 |
| EOS | BSk24 and BSk26. Composite controls in archived Appendix D. | 4.1, 6, archive D |
| Charge coefficient $\alpha$ | 0, 0.20, 0.40, with $\rho_e = \alpha\varepsilon$ | 7.3 |
| Charge profile | Proper source density $\alpha e$, or $\beta e^2$ in the BSk24 control. The latter gives $v' = \beta x_\star^2 e^2/\sqrt{f}$. | 7.6 |
| Correction onset $\rho_{\mathrm{on}}$ | Standard $2 \times 10^{17}\,\mathrm{kg\,m^{-3}}$ or the neutral saturation density. Additional test at $1.5n_{\mathrm{sat}}$. | 7.3, 7.5 |
| Correction coefficients $(A, B)$ | Fitted for each $\alpha$ and $\rho_{\mathrm{on}}$ to reproduce both anchor radii | 7.3 |
| Join $e_0$ | 1.002 times the largest heavy-anchor density, giving 4.15576 or 5.81271 in units of $3 \times 10^{17}\,\mathrm{kg\,m^{-3}}$. | 7.2 |
| Continuation slope $s$ | 15 values between 0.20 and 1.00. The two lower bounds are 0.20 and 0.30. | 7.2, 7.5 |
| Width $\delta_e$ | 0.05, 0.12, 0.30 and 0.50 for the exponential form. Only 0.12 for the rational form. | 7.2, 7.5 |

# Appendix B. Independent tests of radial stability

## B.1 Fixed charge per baryon

For $p = e^2$, the cold first law gives $n = e/(1 + e)$ for unit rest energy per baryon. Fixing the charge per baryon $\lambda$ makes the total charge proportional to baryon number. The first mass maximum then predicts the radial zero on the initially stable branch. We locate the peak independently of the mode calculation. The two central densities agree to within $5.3 \times 10^{-8}$ in relative terms at 960 elements. Table 11 shows convergence of the zero-mode densities toward the independently determined mass peaks as the element count increases.

**Table 11. Central densities at the mass peak and radial zero by element count. The error compares the 960-element zero with the peak using unrounded values.**

| $\lambda$ | Peak | 120 | 480 | 960 | Relative error |
| --- | --- | --- | --- | --- | --- |
| 0.0 | 0.42052881 | 0.42052898 | 0.42052881 | 0.42052881 | $4.91 \times 10^{-9}$ |
| 0.2 | 0.40700717 | 0.40700733 | 0.40700718 | 0.40700717 | $6.98 \times 10^{-9}$ |
| 0.4 | 0.36517677 | 0.36517692 | 0.36517679 | 0.36517679 | $52.54 \times 10^{-9}$ |
| 0.6 | 0.29071946 | 0.29071957 | 0.29071946 | 0.29071946 | $30.60 \times 10^{-9}$ |
| 0.8 | 0.17440185 | 0.17440195 | 0.17440186 | 0.17440186 | $33.56 \times 10^{-9}$ |

## B.2 Analytic charged spheres

At $q^2/R^2 = 0.3$, the largest generalized eigenvalue of $T\mathbf{u} = \gamma A\mathbf{u}$ gives the critical index. Here $T$ is the potential matrix, $A$ the unit-index gradient matrix and $R$ the curvature scale. The maximum fractional difference from Table III of Ref. [19] is $1.792 \times 10^{-6}$ at $r_0/R = 0.924784$. The comparison is limited by the precision of the printed inputs. Table 12 demonstrates agreement with the analytic charged-sphere benchmark across the six curvature ratios, including the steep rise in the critical adiabatic index as the ratio approaches unity.

**Table 12. Critical adiabatic index from Masa et al. [19] and three finite-element meshes.**

| $r_0/R$ | Ref. [19] | 240 | 480 | 960 |
| --- | --- | --- | --- | --- |
| 0.924784 | 3.32947 | 3.3294755 | 3.3294759 | 3.3294760 |
| 0.933863 | 3.86695 | 3.8669512 | 3.8669515 | 3.8669516 |
| 0.942943 | 4.70936 | 4.7093660 | 4.7093663 | 4.7093664 |
| 0.952022 | 6.20193 | 6.2019322 | 6.2019326 | 6.2019328 |
| 0.961102 | 9.47855 | 9.4785403 | 9.4785466 | 9.4785482 |
| 0.970181 | 21.1295 | 21.1292343 | 21.1294591 | 21.1295153 |

## B.3 Self-bound stars

Across seven charge fractions, shooting and finite elements agree within $0.00023\,\mathrm{MeV\,fm^{-3}}$. The three published marker positions in Table 13 come from the upper and lower panels of Fig. 12 of Ref. [18]. Only the middle density exceeds the graphical half-width. Equal radii within that resolution do not resolve the density discrepancy. Energy densities are in $\mathrm{MeV\,fm^{-3}}$. Archived Tables R3 and R19 give the underlying comparisons.

**Table 13. Published markers and shooting zeros. Approximate marker half-widths are $\mathbf{15}\,\boldsymbol{MeV\,fm^{-3}}$ and $\mathbf{0.10}\,\boldsymbol{km}$. They measure plot resolution.**

| $\alpha$ | $E_{\mathrm{plot}}$ | $E_0$ | $E_0 - E_{\mathrm{plot}}$ | $R_{\mathrm{plot}}$ (km) | $R_0$ (km) |
| --- | --- | --- | --- | --- | --- |
| 0.50 | 973.29 | 967.20 | $-6.09$ | 11.518 | 11.527 |
| 0.70 | 768.24 | 788.16 | $+19.92$ | 12.528 | 12.536 |
| 0.90 | 523.14 | 531.17 | $+8.03$ | 14.647 | 14.617 |

# Appendix C. Identifying the first radial crossing

To check the shifted eigensolver, we count negative pivots of $K - \eta W$ using its diagonal entries $d_i$ and off-diagonal entries $b_i$. The recurrence is given by

$$\pi_1 = d_1, \qquad \pi_i = d_i - \frac{b_{i-1}^2}{\pi_{i-1}}. \tag{C1}$$

In Eq. (C1), the signs of the pivots provide the inertia count. For positive definite $W$, the count at $\eta = 0$ gives the number of unstable modes. Both tests use the same variational equation. Figure 7 shows the lowest squared frequencies across the sampled sequences. The enlarged panels near the zeros resolve the sign change, supporting the identification of the first sampled radial instability on each branch.

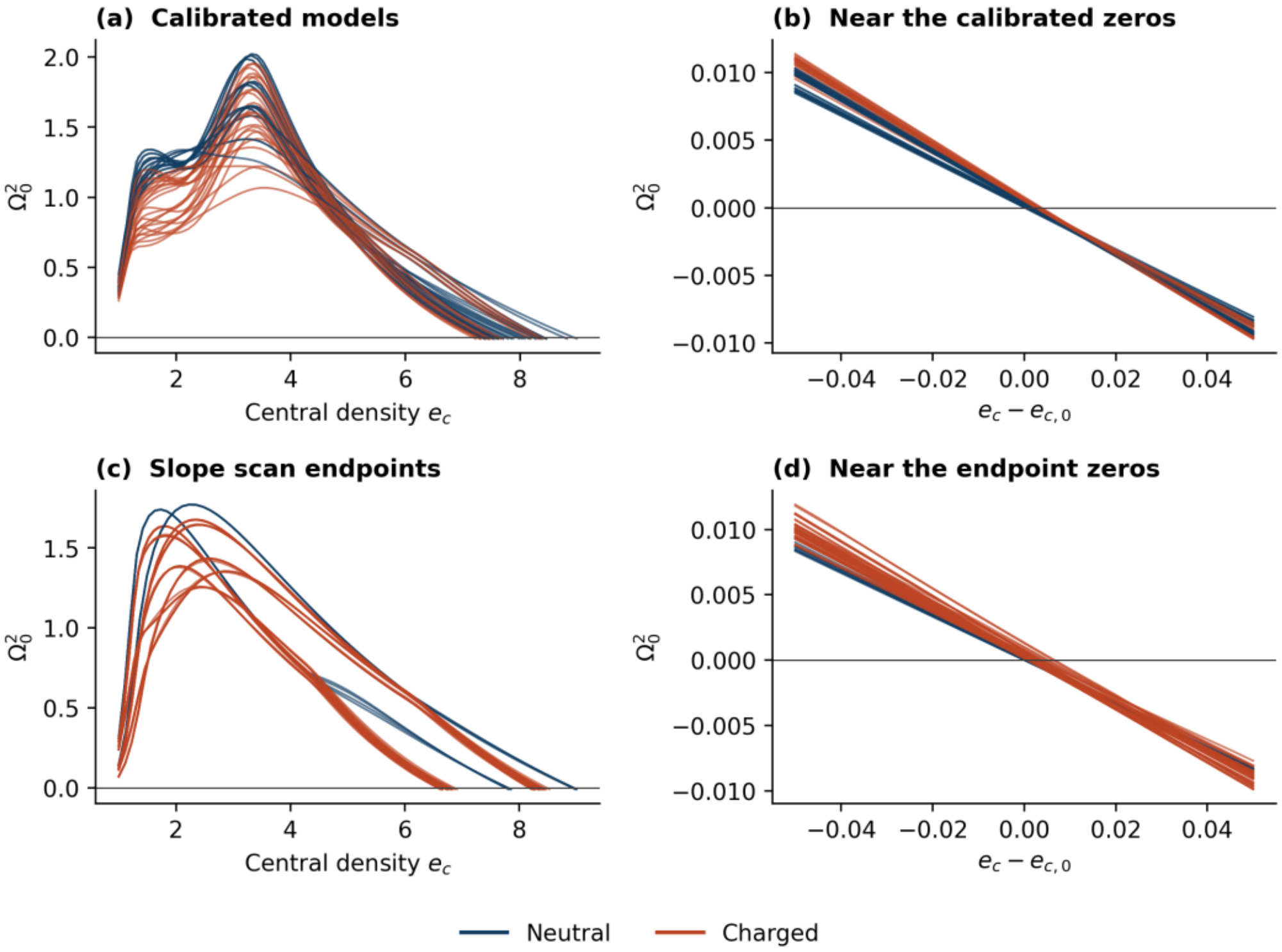

**Figure 7. Lowest squared radial frequency along the sampled branches (left) and near each fitted zero (right). The upper panels show the saturation-onset models. The lower panels show the structural endpoints at $L = 0.30$.**

### Sampling and convergence

The 47 calibrated sequences include twelve pairs at $\alpha = 0.20$, eleven baseline matches and the charged member of the remaining contact at $s_C = 0.30$. The other 48 sequences cover the structural endpoints in Section 7.5.

We sample 64 densities from $e_c = 1$ to one step below $e_{c,0} - 0.05$, then 21 at intervals of $0.005$ across $e_{c,0} \pm 0.05$. Here $e_{c,0}$ is the 480-element root. Each 144-element scan shows a single change from zero to one unstable mode. The 480-element checks at $e_{c,0} \pm 0.001$ bracket all 95 roots.

At 720 elements, the calibrated masses change by less than $7.1 \times 10^{-7}\, M_\odot$. Two intervening crossings could escape detection. The same 85-point check finds one transition for both members of the additional $s_C = 0.20$ upper BSk26 match.

## C.1 Independent integration at zero frequency

We independently implement the nuclear fit and integrate in $t = \sqrt{\ln(e_c/e)}$, using the interior mass $m_{\mathrm{i}}$ and the variables $d = \xi/x$ and $D = \Delta p$. With primes denoting derivatives in $x = x_\star$, the displacement equation and coordinate transformation are

$$d' = gd - \frac{3d + D/(hc_{\mathrm{ad}}^2)}{x}, \qquad \frac{dx}{dt} = -\frac{2te\,c_s^2}{p'}. \tag{C2}$$

Equation (C2) is used together with the equilibrium and pressure-perturbation equations. We integrate the pressure-perturbation equation of Section 7.1 at $\Omega = 0$ alongside Eqs. (2) and (4), starting with $d = 1$ and $D = -3h_c c_{\mathrm{ad},c}^2$. Equation (8) fixes the leading radius at $t = 10^{-5}$. The baseline has $c_{\mathrm{ad}}^2 = c_s^2$. A fourth-order Runge–Kutta step stops at the joins and ends at $e = 10^{-16}$. The step is bounded by $0.12t$ and by a cap doubled above $t = 2$. We locate the first sampled sign change of the final $D$ in increments of $0.30$ in central density above the join and refine it by bracketing.

The slope survey uses a step cap of $0.002$. For the 23 admissible individual stars at baseline pressure contact, reducing the cap from $0.001$ to $0.0005$ changes the zero-mode masses by less than $1.3 \times 10^{-10}\, M_{\odot}$. The difference from the 480-element masses is below $1.24 \times 10^{-6}\, M_{\odot}$. The 48 margins at $L = 0.30$ agree within $2.5 \times 10^{-6}\, M_{\odot}$. Separate 240-element tests bracket 240 shooting zeros at offsets $\pm 0.01$ in central density, covering both neutral endpoints and charged slopes $0.20$, $0.30$ and $0.40$. These checks concern the same physical equations.

### C.2 Sensitivity to the matter response

For a bounded increase of the perturbation derivative, let $z = \min\left(1, \max(0, e/e_{\mathrm{on}} - 1)\right)$, where $e_{\mathrm{on}}$ is the dimensionless saturation onset. In Eq. (18) and the stiffness term of Eq. (20), we replace $c_s^2$ by

$$c_{\mathrm{ad}}^2 = c_s^2 + \eta z^2 (3 - 2z) c_s^2 (1 - c_s^2), \qquad \eta = 0,\ 0.10,\ 0.20. \tag{C3}$$

Equation (C3) defines the modified adiabatic derivative. This change preserves $0 < c_{\mathrm{ad}}^2 \leq 1$ for a causal background. The equilibrium gradient still uses $c_s^2$. The parameter $\eta$ here controls a sensitivity test, independent of the eigenvalue shift. No microscopic composition or weak reaction time is inferred.

## Appendix D. Pressure contact for corrections starting at saturation

### Neutral pressure calibration

For each parent equation of state [9], the target fraction $\tau$ specifies a pressure between the lower and upper edges of the band in Ref. [10]. In Eq. (24) we use the smooth step $S(t) = t^2(3 - 2t)$ and the window

$$W(e) = \begin{cases} S\left((e - 0.40)/0.48\right), & 0.40 < e < 0.88, \\ 1, & 0.88 \leq e \leq 1.90, \\ S\left((3.50 - e)/1.60\right), & 1.90 < e < 3.50, \\ 0, & \text{otherwise.} \end{cases} \tag{D1}$$

We fit $\ln\left[P_{\tau}(n_j)/P_{\mathrm{BSk}}(e_j)\right]$ to $u + v_1 \ln e_j$ on the parent grid $n_j/n_{\mathrm{sat}} = 1 + j/40$ for $j = 0, \ldots, 40$. With $u$ and $v_1$ fixed, we rebuild the neutral and charged baryon-density maps independently. Archived Table R20 lists the calibration coefficients.

### Pressure contact and radius predictions

The charged correction starts at the neutral saturation density. We match the two masses and radii and solve for zero lower-edge clearance on 401 densities. We accept a contact when the absolute residual on 4,001 densities is below $10^{-5}\ \mathrm{MeV\,fm^{-3}}$ and the upper and neutral margins are positive. A negative residual inside that tolerance is a numerical boundary case. The tolerance does not quantify uncertainty in the nuclear band.

The two central densities at each test mass are found independently on the ascending branches. At the paired zeros, the largest mass difference is below $8 \times 10^{-10}\, M_{\odot}$. The four test masses do not determine the maximum radius separation over a continuous sequence. Table 14 shows that the differences at the intermediate test masses remain small while the separation increases at the matched radial limits.

**Table 14. Charged minus neutral radii in metres at the four test masses in solar units and at each pair's own zero-mode mass. The eleven baseline pairs are defined in Table 8.**

| Parent | $\tau$ | $\mathbf{1.20}$ | $\mathbf{1.60}$ | $\mathbf{1.80}$ | $\mathbf{2.12}$ | At $M_0$ |
| --- | --- | --- | --- | --- | --- | --- |
| BSk22 | $0.35$ | $+33.3$ | $-18.0$ | $-31.0$ | $+32.9$ | $+213.0$ |
| BSk22 | $0.50$ | $+53.0$ | $-27.1$ | $-44.9$ | $+40.0$ | $+325.8$ |
| BSk22 | $0.65$ | $+75.0$ | $-36.3$ | $-57.7$ | $+45.6$ | $+425.3$ |
| BSk24 | $0.35$ | $+34.7$ | $-18.2$ | $-30.5$ | $+27.9$ | $+233.3$ |
| BSk24 | $0.50$ | $+53.5$ | $-26.2$ | $-42.3$ | $+33.9$ | $+338.3$ |
| BSk24 | $0.65$ | $+75.2$ | $-34.4$ | $-53.3$ | $+38.7$ | $+429.6$ |
| BSk25 | $0.35$ | $+39.1$ | $-21.6$ | $-39.4$ | $+49.3$ | $+266.6$ |
| BSk25 | $0.50$ | $+58.3$ | $-30.1$ | $-52.8$ | $+55.3$ | $+376.9$ |
| BSk25 | $0.65$ | $+80.5$ | $-38.6$ | $-64.9$ | $+59.8$ | $+470.3$ |
| BSk26 | $0.35$ | $+61.1$ | $-34.8$ | $-58.5$ | $+74.2$ | $+258.0$ |
| BSk26 | $0.50$ | $+97.9$ | $-51.3$ | $-82.3$ | $+80.4$ | $+377.1$ |

# Appendix E. Sensitivity to the calibration

## Pressure profile

We vary the descending argument $(e_h - e)/(e_h - 1.90)$ in Appendix D and the factor $1 - \exp[-(z/w_z)^2]$ in Eq. (23) separately. Each trial uses a new first-law map and radius fit at fixed $\delta e$. At $\tau = 0.50$, raising $e_h$ from $3$ to $4$ increases $\alpha_P$ by $0.0207$. Raising $w_z$ from $0.4$ to $0.6$ increases it by $0.0222$. These tests locate pressure contact only. Table 15 shows the sensitivity of the contact across all three target fractions. The changes reflect the dependence on the selected pressure calibration.

**Table 15. BSk24 charge fraction $\alpha_P$ at pressure contact for three target fractions. The middle row gives the baseline parameters.**

| $e_h$ | $w_z$ | $\tau = 0.35$ | $\tau = 0.50$ | $\tau = 0.65$ |
| --- | --- | --- | --- | --- |
| $3.0$ | $0.5$ | $0.2948$ | $0.3475$ | $0.3875$ |
| $3.5$ | $0.4$ | $0.2930$ | $0.3460$ | $0.3861$ |
| $3.5$ | $0.5$ | $0.3051$ | $0.3582$ | $0.3980$ |
| $3.5$ | $0.6$ | $0.3151$ | $0.3682$ | $0.4075$ |
| $4.0$ | $0.5$ | $0.3150$ | $0.3682$ | $0.4076$ |

## Reference masses

We refit the neutral radii at the four corners of the mass intervals. The neutral slope is particularly sensitive to the heavier reference mass. Table 16 quantifies the resulting variation in the fitted contact fraction, neutral slope and common limiting mass. Increasing the heavier reference mass generally requires a stiffer neutral continuation within this calibration.

**Table 16. BSk24 matches at $\tau = 0.50$. All masses are in $M_\odot$. The final column gives the common zero-mode mass.**

| $M_1$ | $M_2$ | $\alpha_P$ | $s_N$ | $M_0$ |
| --- | --- | --- | --- | --- |
| 1.381 | 2.004 | 0.3492 | 0.6382 | 2.2070 |
| 1.381 | 2.142 | 0.3616 | 0.9449 | 2.2555 |
| 1.455 | 2.004 | 0.3551 | 0.6272 | 2.2038 |
| 1.455 | 2.142 | 0.3685 | 0.9234 | 2.2529 |

### Pressure-band extraction

We intersect the two vector edges in Fig. 1(a) of Ref. [10] at 4,001 densities. The largest differences from interpolation through the 41 knots are $0.00260$ and $0.00440\,\mathrm{MeV\,fm^{-3}}$. We then shift each edge inward or outward by $0.05$ PDF point along both axes, equivalent to $0.000404$ in $n_b/n_{\mathrm{sat}}$ and $0.00888\,\mathrm{MeV\,fm^{-3}}$ in pressure. The density arguments are clipped at the endpoints.

For each neutral calibration we retain the two reference stars and refit the charged coefficients, central densities and $\alpha_P$ under all three edge prescriptions. The largest changes from the interpolated contacts are $0.000029$ for the direct edges, $0.00172$ inward and $0.00166$ outward, rounded up. The upper BSk26 contact is $0.42329$, $0.42233$ and $0.42424$, respectively. These shifts test graphical extraction while keeping the neutral targets fixed.

At $\alpha = 0.420$ the BSk26 upper target retains $0.03453\,\mathrm{MeV\,fm^{-3}}$ after the inward shift. In the $B$ survey, the same shift moves the grazing BSk25 margin from $+0.00893$ to $-0.00496\,\mathrm{MeV\,fm^{-3}}$. Doubling the band half-width raises the minimum $B$ clearance to $0.416\,\mathrm{MeV\,fm^{-3}}$. No joint probability is attached to either test.

## Appendix F. Additional observables

### Slow rotation with corotating charge

At first order in uniform rotation [40] with angular velocity $\Omega$, let $x = x_\star$, $u = \Omega - \omega$, $j = \sqrt{f}\,e^{-\psi}$ and $A_\phi = a(x)\sin^2\theta$. With $Y = x^4 j u'$ and $V = e^{\psi}\sqrt{f}\,a'$, the angular momentum constraint and Maxwell equation give

$$Y' = \frac{4x^4 h\,e^{-\psi}u}{\sqrt{f}} - 4va', \qquad V' = \frac{2e^{\psi}a}{x^2\sqrt{f}} - (vu)'. \tag{F1}$$

We integrate the coupled system in Eq. (F1). Two regular solutions at $x = 10^{-5}$ span the central value of $u$ and the coefficient of $a \sim x^2$. We match $u, Y, a, V$ at the surface. In vacuum $Y + 4va = 6J$ is constant. At the outer boundary we impose $xa' + a = 0$ and $u + 2J/x^3 = 1$ to exclude a uniform applied field and set the spin normalization.

The moment of inertia $I = J/\Omega$ includes angular momentum in the exterior field. Moving the outer boundary from $64R$ to $128R$ changes $I/(MR^2)$ by less than $2 \times 10^{-10}$ in 92 integrations. On 129 exterior points, the largest relative drift of $Y + 4va$ is $1.18 \times 10^{-12}$. Table 17 shows that the charged moment of inertia is consistently smaller at both reference masses for the four midpoint targets despite equality of the two masses and radii.

**Table 17. Dimensionless moment of inertia $I/(MR^2)$ at the midpoint target. Neutral ($N$) and charged ($C$) stars have the same mass and radius at each reference mass.**

| Parent | $\alpha_P$ | Light $N$ | Light $C$ | Heavy $N$ | Heavy $C$ |
| --- | --- | --- | --- | --- | --- |
| BSk22 | 0.3461 | 0.35835 | 0.34197 | 0.44405 | 0.42406 |
| BSk24 | 0.3582 | 0.35772 | 0.34016 | 0.44369 | 0.42244 |
| BSk25 | 0.3720 | 0.35798 | 0.33892 | 0.44594 | 0.42245 |
| BSk26 | 0.3828 | 0.35539 | 0.33398 | 0.44776 | 0.42089 |

## Independent checks of the rotation calculation

For neutral stars, the Hartle equation [41] reduces to $u'' + (4/x - xh/f)u' - 4hu/f = 0$. We integrate it in the density coordinate of Appendix C with regular central data. Matching to $u = \Omega - 2J/x^3$ gives $I = x_s^4 u_s'/[6(u_s + x_s u_s'/3)]$. The 46 neutral values of $I/(MR^2)$ agree with the coupled solver within $2.24 \times 10^{-7}$.

For both anchors of the four midpoint contacts and the upper BSk25 contact, we also solve the charged system by collocation in $\ln x$ for $u$, $xu'$, $a/x^2$ and $a'/x$. We impose regularity at the inner boundary and the two exterior conditions at $128R$. The ten absolute differences in $I/(MR^2)$ are below $2.90 \times 10^{-8}$. Collocation shares the equilibrium background and charge-current prescription.

## Weak-charge limit

With $\chi = Q_{\mathrm{SI}}/\left(M_{\mathrm{SI}}\sqrt{4\pi\epsilon_0 G}\right)$, integrating Eq. (7) on the neutral background yields

$$\frac{\chi}{\alpha} = \frac{1}{\mu_s} \int_0^{x_{\star,s}} \frac{x_\star^2 e(x_\star)}{\sqrt{f(x_\star)}} \, dx_\star + O(\alpha^2). \tag{F2}$$

Weak-charge integrations using Eq. (F2) agree within $2 \times 10^{-8}$ fractionally. Archived Appendix J gives the field scales.